\documentclass[11pt,letterpaper]{article}
\ifdefined\pdfminorversion
\fi
\PassOptionsToPackage{table}{xcolor}
\usepackage[margin=1in]{geometry}
\usepackage{newtxtext}
\usepackage{graphicx,booktabs,amsmath,amssymb,caption,subcaption,wrapfig}
\usepackage[numbers,sort&compress]{natbib}
\usepackage[T1]{fontenc}
\usepackage{microtype,xurl,mathtools,enumitem,multirow,placeins,needspace}
\usepackage{algorithm,algorithmic,adjustbox}
\definecolor{cvprblue}{rgb}{0.21,0.49,0.74}
\usepackage[breaklinks,colorlinks,allcolors=cvprblue,pdfusetitle]{hyperref}
\usepackage[capitalize]{cleveref}
\allowdisplaybreaks[1]

\definecolor{oursrow}{gray}{0.92}

\newcommand{\norm}[1]{\lVert #1 \rVert}

\input{frontmatter-style}

\title{AVCache: Cross-Modal-Aware Diffusion Caching\texorpdfstring{\\}{ }for Fast Audio-Video Generation}
\author{Jiahao Tian\textsuperscript{1}\quad
  Qingsong Xie\textsuperscript{2,\textdagger}\quad
  Zhifeng Li\textsuperscript{1}\quad
  Chi Zhang\textsuperscript{1,\textdagger}\\[0.4em]
  {\small \textsuperscript{1}Westlake University\quad
          \textsuperscript{2}Shanghai Jiao Tong University}\\[0.3em]
  {\small \textsuperscript{\textdagger}Corresponding author}}
\hypersetup{pdfauthor={Jiahao Tian, Qingsong Xie, Zhifeng Li, Chi Zhang}}
\date{}

\begin{document}
\raggedbottom
\setcounter{topnumber}{4}
\setcounter{bottomnumber}{3}
\setcounter{totalnumber}{6}
\renewcommand{\topfraction}{0.9}
\renewcommand{\bottomfraction}{0.8}
\renewcommand{\textfraction}{0.08}
\renewcommand{\floatpagefraction}{0.75}
\setlength{\textfloatsep}{12pt plus 2pt minus 2pt}
\setlength{\floatsep}{10pt plus 2pt minus 2pt}
\setlength{\intextsep}{12pt plus 2pt minus 2pt}
\makeagilabfrontmatter{\begin{abstract}
    Audio-video diffusion transformers (AV-DiTs) generate video with synchronized audio, but sampling takes dozens of costly dual-stream passes. Training-free caching assumes a single modality, whereas an AV-DiT's streams interact at every block: caching one feeds stale features into the other.
We present AVCache, exploiting the streams' compute asymmetry: audio, with negligible step latency, is computed every step, while caching targets the video stream. On skip steps, cached per-layer video-to-audio (V2A) attention residuals keep audio visually conditioned. Skips are gated by combining an online Kalman-filter estimate of video drift with Cross-Modal Coupling Invariance, our finding that cross-modal influence, relative to a modality's own change, depends only on the timestep and is calibrated once. At compute steps, AVCache periodically recomputes only AV-critical tokens, located via V2A attention, and fast-changing tokens. Experiments on LTX-2 and Ovi show substantial acceleration with negligible degradation in video quality, audio quality, and audio-visual alignment.

  \end{abstract}}
\section{Introduction} 
Audio-video diffusion transformers (AV-DiTs)~\citep{hacohen2026ltx2,low2025ovi} represent the state-of-the-art frontier in multi-modal generation. By leveraging a dual-stream backbone and continuous latent space modeling, AV-DiTs jointly synthesize high-fidelity videos and their synchronized sound effects within a unified denoising process, powering key applications ranging from film production to immersive interactive media. However, these models require dozens of complete forward passes through the dual-stream network during iterative denoising, making prohibitive inference latency a core bottleneck that restricts their practical deployment and real-world application.

Recently, training-free feature caching~\citep{liu2025teacache,ma2025magcache,zou2025toca,liu2025taylorseer} has emerged as a promising approach to accelerate diffusion models by reusing intermediate representations across adjacent denoising steps instead of recomputing them from scratch. However, directly applying these single-modality caching methods to dual-stream AV-DiTs leads to fundamental failures. The primary bottleneck lies in the fact that the audio and video streams in AV-DiTs are strongly coupled via layer-wise cross-modal attention. Naively adopting single-modality caching strategies causes stale features from one stream to be cross-modally injected into the other, triggering a cross-modal error accumulation that is entirely invisible to existing unimodal caching criteria. Furthermore, the two modalities exhibit drastic asymmetry in token scale and in the dynamic stability of their denoising trajectories, as shown in Figure~\ref{fig:latency}. Consequently, existing unimodal skipping criteria and shared scheduling mechanisms inevitably sacrifice one modality for the other, severely compromising audio-video alignment quality.

In this paper, we pursue cache-based acceleration tailored to AV-DiTs, building on the key observation of strong modality asymmetry. 
This asymmetry inspires \textbf{AVCache}, a modality-asynchronous cache: since audio is nearly free, it caches only the video stream and recomputes audio every step, preserving audio quality at negligible cost.
During reuse steps, the video continues to evolve while audio would otherwise be conditioned on stale visual features, causing the sound to gradually fall out of step with the visuals—precisely the cross-modal coupled error described above. The key idea of AVCache here is therefore to inject the cached V2A correction into audio on these steps, preserving cross-modal coupling and AV alignment. We term this combination \textbf{Coupling-Preserving Asynchronous Schedule (CAS)}.

To decide when to cache or reuse the video residual, we develop a cross-modal-aware criterion. Since the two modalities are bidirectionally coupled, we decompose the cache error into the video's own unimodal error and a cross-modal error.
For the video's own error, existing heuristic cache criteria~\citep{bu2025dicache,liu2025teacache} fail when extended to multi-modal AV-DiTs. We find, however, that the output-to-input change ratio evolves smoothly across steps, allowing AVCache to track it online with a Kalman filter to predict output drift from observed input changes.
For the cross-modal component, we identify a key regularity in AV-DiTs termed Cross-Modal Coupling Invariance: while absolute cross-modal influence varies drastically across different prompts, its ratio to the modality's own output change depends exclusively on the denoising timestep. By combining this invariance with the Kalman-predicted output drift and the audio's measured drift, AVCache accurately estimates the coupled error to guide precise, cross-modal-aware skip decisions.

Going beyond step-level skipping, AVCache further exploits token-level spatial redundancy. In visual diffusion models, ClusCa~\citep{zheng2025clusca} updates a representative token in each spatial cluster, while profiling-based feature reuse~\citep{ma2025profiling} refreshes foreground features more often than background features. Unlike single-modality video generation, joint audio-video generation contains what we define as AV-critical tokens: tokens from sound-emitting regions that decisively shape perceived quality and dominate the audio stream's visual conditioning, thereby governing audio-video alignment. We find the V2A cross-attention map localizes these regions for free. AVCache therefore recomputes selectively at a finer granularity, refreshing on compute steps only the AV-critical tokens and those with rapid velocity dynamics.

Our contributions are:
(1) Motivated by strong modality asymmetry, we propose \textbf{AVCache}, the first training-free diffusion-cache method for AV-DiTs, whose middle-stage Coupling-Preserving Asynchronous Schedule caches only video, recomputes audio every step at nearly zero cost, and injects cached V2A residuals on video-reuse steps to preserve visual conditioning and AV alignment.
(2) We identify Cross-Modal Coupling Invariance: the ratio of cross-modal influence to a modality's own output change depends only on the timestep. Calibrated once offline and combined with online Kalman-filter drift prediction, it yields a cross-modal-aware video-reuse criterion.
(3) We further extend caching to the token level: the V2A cross-attention map localizes AV-critical tokens for free, so recomputation refreshes only these and the fastest-changing tokens.

\section{Related Work}

\noindent\textbf{Training-free diffusion caching.}
Diffusion caching accelerates sampling without retraining by reusing intermediate features across adjacent denoising steps~\citep{ma2024deepcache,selvaraju2024fora}. Reuse can target blocks with similar features~\citep{chen2024deltadit,zhang2025blockdance} or individual tokens~\citep{zou2025toca,zou2024duca}. One line designs timestep-level caching rules~\citep{lei2026budget,lv2026navicache,zhao2026bag}: TeaCache \citep{liu2025teacache} predicts temporal redundancy from input differences with a polynomial estimator, EasyCache \citep{zhou2025easycache} substitutes an empirical transformation-rate law, MagCache \citep{ma2025magcache} skips steps via magnitude-aware error modeling, and DiCache \citep{bu2025dicache} lets the model self-schedule its cache via a shallow-layer online probe. The other, opened by TaylorSeer \citep{liu2025taylorseer}, forecasts reusable features from multi-step caches via Taylor-style extrapolation; SpeCa \citep{liu2025speca} adds speculative sampling, predicting later-timestep features from fully computed reference steps; HiCache \citep{feng2025hicache} adopts a Hermite basis to better track non-monotonic feature trajectories.
Video-specific methods also adapt reuse to the input or the attention module. AdaCache~\citep{kahatapitiya2025adacache} adjusts the refresh schedule to the motion in each video. Pyramid Attention Broadcast~\citep{zhao2024pab} reuses attention outputs for different numbers of steps depending on the attention type, while FasterCache~\citep{lv2025fastercache} also exploits redundancy between the two branches of classifier-free guidance~\citep{ho2022cfg}.

\noindent\textbf{Joint audio-video generation.}
Beyond silent video synthesis, a growing line of work generates video and audio jointly~\citep{tang2023codi,hayakawa2025mmdisco}. Early efforts such as MM-Diffusion and AV-DiT \citep{ruan2023mmdiffusion,wang2024avdit} learn synchronized audio-visual content via multimodal joint training, conditioned on video and optional text. Seeing and Hearing~\citep{xing2024seeing} aligns the latents of pretrained audio and visual diffusion models during sampling. JavisDiT \citep{liu2025javisdit} injects hierarchical spatio-temporal priors into a joint audio-video diffusion transformer for fine-grained synchronization. More recently, production-scale open-source models including LTX-2, Ovi, and MOVA \citep{hacohen2026ltx2,low2025ovi,openmoss2026mova} converge on a dual-stream design. UniAVGen~\citep{zhang2026uniavgen} uses asymmetric cross-attention between the two streams and emphasizes facial regions for human-centric synchronization.
These dual-stream AV-DiTs are the systems we accelerate, and to our knowledge, AVCache is the first training-free diffusion cache for joint audio-video models.

\section{Method}

\subsection{Preliminaries}
\label{sec:Preliminary}

\noindent\textbf{Joint Audio-Video Flow Matching.}
Joint audio-video generation denoises audio and video latents $x^a$ and $x^v$ in parallel under a shared flow matching schedule with linear interpolation~\citep{lipman2022flow,liu2023rectifiedflow}. Both modalities share one timestep but draw independent Gaussian priors $x_1^m \sim \mathcal{N}(0, I)$:
\begin{equation}
    x_t^m = (1 - t)\, x_0^m + t\, x_1^m, \quad m \in \{v, a\},
\end{equation}
where $x_0^m$ denotes the clean latent of modality $m$. A dual-stream model $f_\theta = (f_\theta^a, f_\theta^v)$ jointly predicts both modalities' velocities, the two streams exchanging information via cross-modal attention layers. During sampling, a deterministic ODE solver integrates both streams in parallel as $dx_t^m = f_\theta^m(x_t^a, x_t^v, t, c)\, dt$, where $c$ denotes the text condition.

\noindent\textbf{Residual caching and drift.}
We denote the output of AV-DiTs on modality $m\in\{v,a\}$ as $O_t^m=I_t^m+R_t^m$ (where $O_t^m=f_\theta^m(x_t^a, x_t^v, t, c)$, $I_t^m = x_t^m$ and $R_t^m$ is the residual). A per-modality residual cache stores the most recently computed residual as $\hat{R}^m$, so that skipping modality $m$ can be approximated as $O_t^m=I_t^m+\hat{R}^m$. 
We further write $\Delta I_t^m=\norm{I_t^m-I_{t-1}^m}_1$ and $\Delta O_t^m=\norm{O_t^m-O_{t-1}^m}_1$ for the adjacent-step total changes in the input and output of modality $m$.

\subsection{Three Stages}

\noindent\textbf{Per-modality redundancy is asymmetric and stage-dependent.}

\begin{wrapfigure}{r}{0.58\textwidth}
  \captionsetup{font=small}
  \centering
  \begin{subfigure}[b]{0.485\linewidth}
    \centering
    \includegraphics[width=\linewidth]{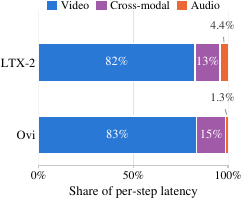}
    \caption{Latency split.}
    \label{fig:latency}
  \end{subfigure}
  \hfill
  \begin{subfigure}[b]{0.485\linewidth}
    \centering
    \includegraphics[width=\linewidth]{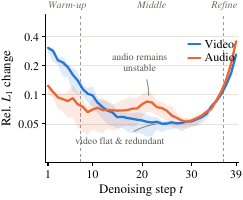}
    \caption{Relative $L_1$ change.}
    \label{fig:rell1}
  \end{subfigure}
  \caption{\textbf{Modality asymmetry in AV-DiTs.} (a) The audio stream costs only $4.4\%$ (LTX-2) and $1.3\%$ (Ovi) of a denoising step's latency. (b) Per-step relative $L_1$ change.}
  \label{fig:asymmetry}
\end{wrapfigure}
\noindent Curves of the per-step relative $L_1$ change, i.e., $\frac{\Delta O_t^m}{\norm{O_{t-1}^m}_1}$, on AV-DiTs (Fig.~\ref{fig:rell1}) show that video is flat and highly redundant through the middle of denoising while audio remains unstable there, and both modalities change fastest early (global structure and temporal alignment form) and late (detail refinement). Based on this phenomenon, we divide the overall denoising process into three stages.

\noindent\textbf{Warm-up Stage.} Early denoising steps exhibit non-stationary, chaotic dynamics and determine the output's global structure, namely the video layout and the audio's temporal structure, which anchor the subsequent cross-modal temporal alignment. So we keep the original fully synchronous sampling here.

\begin{figure}[htbp]
  \centering
  \includegraphics[width=\linewidth]{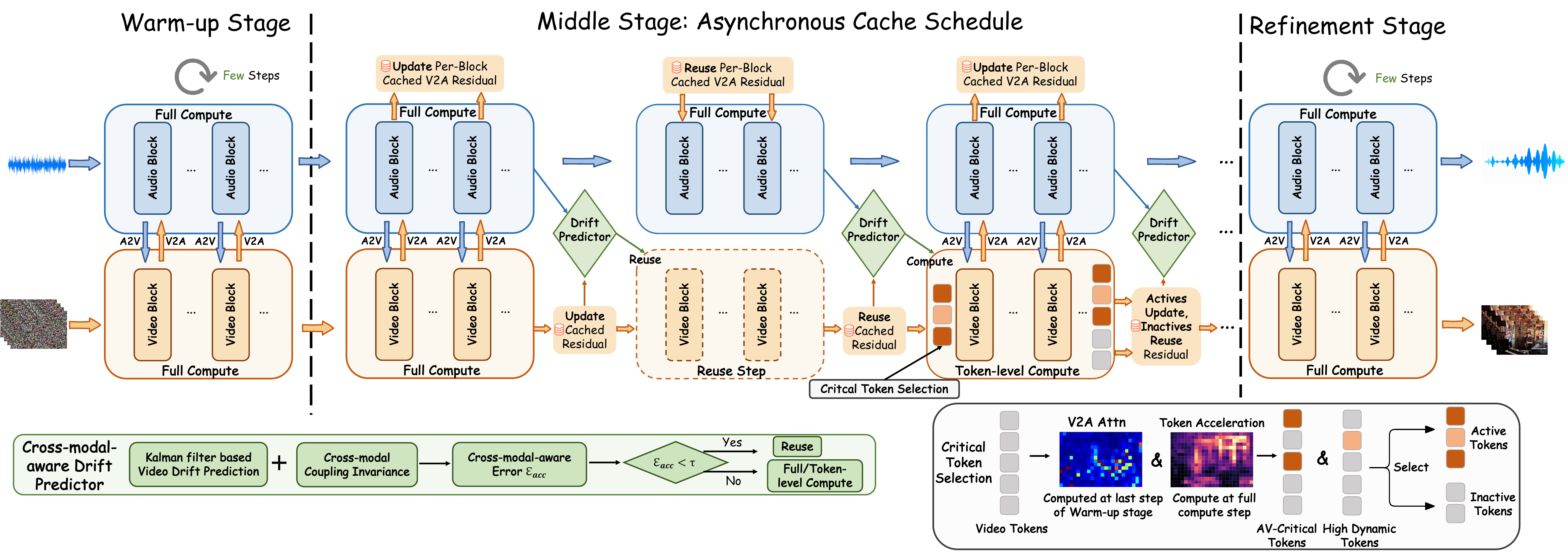}
  \caption{\textbf{Overview of AVCache.} AVCache divides denoising into a warm-up stage, a middle stage with an asynchronous schedule, and a refinement stage. In the middle stage, audio is computed every step, while video reuse is gated by a cross-modal-aware criterion combining online Kalman drift prediction and Cross-Modal Coupling Invariance. On reuse steps, cached per-block V2A residuals keep audio visually conditioned. Triggered compute steps interleave selective computation of critical tokens with full compute for further acceleration.}
  \label{fig:pipeline}
\end{figure}

\noindent\textbf{Middle Stage.} The middle stage is the core of AVCache (Fig.~\ref{fig:pipeline}) and carries all three of its components: a coupling-preserving asynchronous schedule, a cross-modal-aware skip criterion, and AV-criticality-guided selective token compute, developed in the next three subsections.

\noindent\textbf{Refinement Stage.}
In the final few steps of denoising, the pipeline concludes with a refinement phase dedicated to detail enhancement of the audio and the video. 

\subsection{Coupling-Preserving Asynchronous Schedule}
Although AV-DiTs denoise the two modalities jointly, the modalities are inherently \textbf{asymmetric}: the audio latent occupies far fewer tokens, so audio accounts for only $1$--$5\%$ of the per-step inference latency in AV-DiTs~\citep{hacohen2026ltx2, low2025ovi, liu2025javisdit} (Fig.~\ref{fig:latency}). In the middle stage, AVCache therefore schedules the two streams asynchronously: audio is evaluated at every step, at almost no cost in inference time, while diffusion caching is directed at the video stream.

This design immediately raises a \textbf{synchronization challenge}: every audio block expects a V2A cross-attention residual, which becomes unavailable when the video branch is skipped. Dropping these residuals removes visual conditioning, whereas retaining all per-layer video keys and values to recompute V2A attention costs substantial memory and computation. AVCache instead caches, at each video compute step, the residual $\delta_l$ that block $l$'s V2A cross-attention adds to the audio stream. On video-reuse steps V2A attention is bypassed and $\delta_l$ is added directly to the incoming audio latent. This layer-wise injection preserves the cross-modal coupling path throughout the audio stream at a small fraction of the cost of caching per-layer video keys and values.

\subsection{Cross-Modal-Aware Skip Criterion}

The asynchronous schedule above only requires deciding when to cache or reuse the video residual. Specifically, since the two modalities are bidirectionally coupled, we decompose the cache error into the video's own unimodal error and a cross-modal error, and develop a cross-modal-aware skip criterion for the schedule.

\begin{figure}[htbp]
  \centering
  \includegraphics[width=0.9\columnwidth]{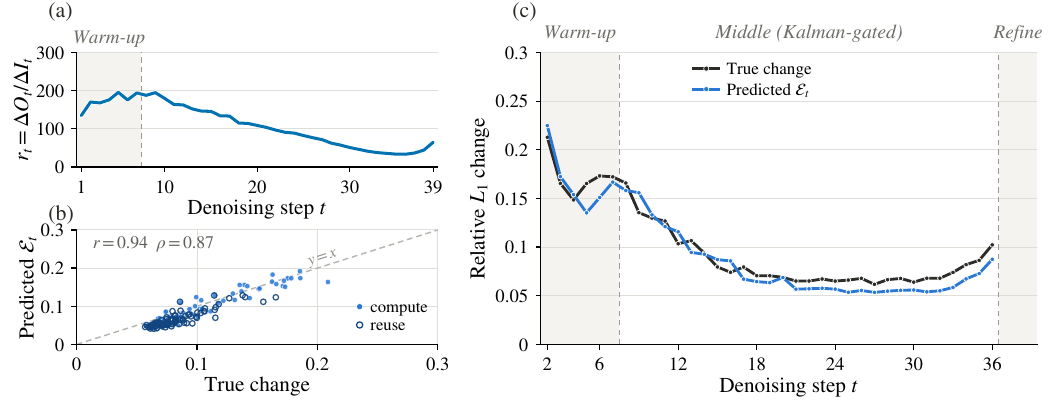}
  \caption{\textbf{Input-output dynamics and Kalman prediction fidelity.}
  (a) The output-to-input ratio evolves smoothly along the denoising trajectory.
  (b) Predicted relative output changes closely match the true relative $L_1$ changes across prompts.
  (c) On a representative trajectory, the Kalman predictions track the true changes throughout the middle stage.}
  \label{fig:kalman_io_fidelity}
\end{figure}

\noindent\textbf{Kalman-filter-based drift prediction.}
We first consider the video's own cache error. Following prior work~\citep{zhou2025easycache, liu2025teacache}, we represent it by the output variation $\Delta O_t^m$: a smaller change between consecutive steps means a smaller error of reusing the previous cache. Existing heuristic criteria, and the single-modality regularities they exploit, however, fail on AV-DiTs, plausibly because the video latent is additionally influenced by audio and its intrinsic structure therefore differs. Visualizing the output-to-input ratio $r_t^m={\Delta O_t^m}/{\Delta I_t^m}$ (Fig.~\ref{fig:kalman_io_fidelity}(a)), we surprisingly find that it evolves smoothly across steps: the relation between input and output changes is locally stable and traces a structured manifold.

Motivated by this local stability, we recast output-variation prediction as recursive Bayesian estimation in a linear Gaussian state-space model~\citep{lv2026navicache}, where $r_t^m$ is a latent state evolving as a Gaussian random walk and the ratios observed at compute steps are its noisy measurements. AVCache solves this exactly with a Kalman filter~\citep{kalman1960}, tracking the Gaussian posterior through its two sufficient statistics, the minimum mean-square-error (MMSE) estimate $\hat{r}_t^m$ and its error variance $P_t^m$, which keeps the estimator aware of its own reliability. The process and measurement models at step $t$ are:
\begin{equation}
r_t^m=r_{t-1}^m+w_{t},\qquad 
z_t^m=r_t^m+\epsilon_t,
\label{eq:kf-model}
\end{equation}
where $z_t^m$ is the observed ratio, available at compute steps; $w_t\sim\mathcal{N}(0,Q)$ is the process noise, whose variance $Q$ encodes the intrinsic drift, or inertia, of the ratio; and $\epsilon_t\sim\mathcal{N}(0,R)$ is the measurement noise, whose variance $R$ models the observational turbulence.

The recursive estimation proceeds in two stages. \emph{Prediction} propagates the previous posterior forward, $\hat{r}_{t|t-1}^m=\hat{r}_{t-1|t-1}^m$ and ${P}_{t|t-1}^m=P_{t-1|t-1}^m+Q$, the inflation by $Q$ reflecting that confidence decays while the ratio drifts unobserved. \emph{Observational rectification} then corrects this prediction along the innovation $z_t^m-\hat{r}_{t \mid t-1}^m$ whenever an exact computation yields $z_t^m$:
\begin{equation}
\hat{r}_{t \mid t}^m=\hat{r}_{t \mid t-1}^m+K_t^m\bigl(z_t^m-\hat{r}_{t|t-1}^m\bigr),
\label{eq:kf-update}
\end{equation}
where the uncertainty contracts to $P_{t|t}^m=\bigl(1-K_t^m\bigr){P}_{t|t-1}^m$ and the Kalman gain admits the closed form $K_t^m={{P}_{t|t-1}^m}/({P}_{t|t-1}^m+R)$. Both derivations and more details are in the supplementary.

In the warm-up stage, we mandate full computation to construct an unbiased initialization for the ratio's state mean $\hat{r}^m$ and the error variance $P^m$.
In the middle stage, the predicted state of step $t$  then yields the estimated total video output variation $\Delta \hat{O}_t^m=\hat{r}_{t|t-1}^m \cdot \Delta I_t^m$.
Following EasyCache~\citep{zhou2025easycache}, we define the cache error of the video, i.e., its output change rate, as the ratio of this estimated change to the latest output, $\mathcal{E}_t=\Delta \hat{O}_t^m/\norm{O_t^m}_1$.
As shown in Fig.~\ref{fig:kalman_io_fidelity}(b,c), the predicted $\mathcal{E}_t$ closely tracks the curve of the true relative $L_1$ change, confirming the fidelity of the online drift estimation.

\noindent\textbf{Cross-Modal Coupling Invariance.}
The Kalman filter above tracks each modality's drift in isolation. For joint audio-video generation, however, this global unimodal error alone misses the cross-modal influence at step $t$: drift from cross-modal interaction concentrates in regions critical to audio-visual alignment, to which a global video drift measure is largely blind. Moreover, the audio stream, computed every step, reads a stale video latent on video-skip steps, injecting an uncharacterized error into audio.

We define the A2V cross-modal influence as $\Delta O_t^{a2v}=\norm{f_\theta^v(x_t^a, x_{t-1}^v, t-1, c)-f_\theta^v(x_{t-1}^a, x_{t-1}^v, t-1, c)}_1$, the video-output change induced by the audio alone: the audio latent is perturbed slightly along the solver step direction with the video latent and timestep fixed, and the difference from the previous-step output is measured. We define the A2V coupling influence $S_t^{a2v}$ as its ratio to the video's total output change,
\begin{equation}
S_t^{a2v}=\frac{\Delta O_t^{a2v}}{\Delta O_t^v}.
\label{eq:a2v_shares}
\end{equation}

\begin{wrapfigure}{r}{0.58\textwidth}
  \captionsetup{font=small}
  \centering
  \begin{subfigure}[b]{0.485\linewidth}
    \centering
    \includegraphics[width=\linewidth]{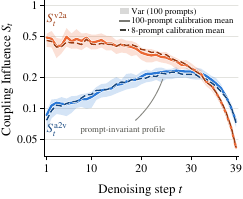}
    \caption{LTX-2.}
    \label{fig:coupling-ltx2}
  \end{subfigure}
  \hfill
  \begin{subfigure}[b]{0.485\linewidth}
    \centering
    \includegraphics[width=\linewidth]{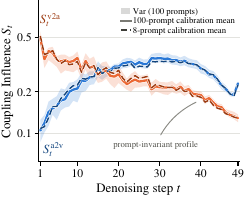}
    \caption{Ovi.}
    \label{fig:coupling-ovi}
  \end{subfigure}
  \caption{\textbf{Cross-Modal Coupling Invariance.} Coupling influence $S_t^{a2v}$ and $S_t^{v2a}$ along LTX-2 and Ovi trajectories (log scale). Both coupling influences show a prompt-invariant profile governed only by the timestep, which a small prompt set already reproduces.}
  \label{fig:coupling}
\end{wrapfigure}
Probing AV-DiTs such as LTX-2 and Ovi reveals a common regularity we term \textbf{Cross-Modal Coupling Invariance}: while the absolute magnitude $\Delta O_t^{a2v}$ varies drastically across prompts, the ratio $S_t^{a2v}$ remains essentially prompt-invariant through the mid and late denoising stages and is determined solely by the timestep (Fig.~\ref{fig:coupling}). We observe this invariance remains stable across different samplers, classifier guidance, resolutions and video lengths (with details in the supplementary).

The V2A direction admits a different treatment. Unlike A2V, whose output variation relies on the Kalman filter's prediction, audio is cheaply computed at every step even while video is skipped, so its output is always available. The V2A cross-modal influence is then the error from audio reading the video latent frozen at the last video-compute step $t$ rather than a fresh one.
With $x_t^v$ reused up to step $t+k$ ($k\ge 1$), we denote the stale error at step $t+j$ ($1\le j\le k$) as $\Delta O_{t+j}^{v2a}=\norm{f_\theta^a(x_{t+j}^a, x_t^v, t+j, c)-f_\theta^a(x_{t+j}^a, x_{t+j}^v, t+j, c)}_1$, the output difference between stale and fresh video conditioning, where audio receives the stale conditioning through the V2A delta injection above.
The total audio output variation relative to the last video-compute step is $\Delta O_{t+j}^a=\norm{f_\theta^a(x_{t+j}^a, x_t^v, t+j, c)-f_\theta^a(x_t^a, x_t^v, t, c)}_1$. Analogously to A2V, the error ratio at step $t+j$, after $j$ stale-video reuses, is $\Delta O_{t+j}^{v2a}/\Delta O_{t+j}^a$. We find this ratio fairly stable in the mid and late stages over the window $t+1$ to $t+k$ for moderate reuse (max reuse step $k=5$; see the supplementary for the error-ratio stability within the reuse window). We therefore define the V2A coupling influence as the window mean
\begin{equation}
S_t^{v2a}=\frac{1}{k}\sum_{j=1}^{k}\frac{\Delta O_{t+j}^{v2a}}{\Delta O_{t+j}^a}.
\label{eq:share-v2a}
\end{equation}
Cross-Modal Coupling Invariance also holds in this direction: $S_t^{v2a}$ remains essentially stable across prompts at each timestep. Combining $S_t^{v2a}$ with the output variation measured since the last compute step yields the cumulative error the stale video injects into the audio stream.
Consequently, $S_t^{a2v}$ and $S_t^{v2a}$ (with $k$ set to the max reuse step $5$) can be calibrated once on a small set of denoising trajectories and reused at inference, as the $8$-prompt overlay in Fig.~\ref{fig:coupling} confirms.

\noindent\textbf{Cross-modal-aware skip criterion.}
Let $t_1$ denote the step of the most recent video computation and $t_2$ the current step, so that every intermediate step $t\in(t_1, t_2]$ contributes the video cache error $\mathcal{E}_t$ defined above.

We then estimate the drift error from cross-modal coupling. For A2V, combining the video output variation estimated at step $t$ with the Cross-Modal Coupling Invariance (Eq.~\eqref{eq:a2v_shares}) yields the A2V drift, $\mathcal{E}_t^{a2v} =S_t^{a2v} \cdot \mathcal{E}_t$. For V2A, the video latent frozen at $t_1$ injects a stale error into the audio stream. Since audio is computed at every step, the true audio outputs at the current and last video-compute steps, $O_{t_2}^a$ and $O_{t_1}^a$, are available. By the definition of $S_t^{v2a}$ (Eq.~\eqref{eq:share-v2a}) and its invariance, the \textbf{cumulative} stale error the frozen video imposes on audio is estimated as $\mathcal{E}_{acc}^{v2a} = S_{t_1}^{v2a} \cdot \frac{\norm{O_{t_2}^a-O_{t_1}^a}_1}{\norm{O_{t_1}^a}_1}$.

At each step, the total cumulative error is:
\begin{equation}
  \mathcal{E}_{acc}=\sum_{t\in(t_1,t_2]} \mathcal{E}_{t} + \sum_{t\in(t_1,t_2]}\mathcal{E}_{t}^{a2v} +  \lambda_{v2a} \cdot \mathcal{E}_{acc}^{v2a},
\label{eq:gate}
\end{equation}
and video is skipped if $\mathcal{E}_{acc}<\tau$, otherwise computed.
Since each term is normalized by its own modality's output magnitude, the audio and video error scales are not directly comparable. $\lambda_{v2a}$ (set as $1.5$ empirically; discussed in the supplementary) maps the audio-side error from stale visual conditioning onto the common cache-risk scale and sets the gate's sensitivity to V2A degradation.
Highly coupled steps thus accumulate the budget faster, triggering earlier recomputation and refreshing the V2A source.

\subsection{AV-Criticality-Guided Selective Token Compute}
\label{sec:selective-token-compute}

\noindent\textbf{V2A attention is a cheap proxy for AV-critical tokens.}
Prior sound-source localization work learns to associate sounds with visible regions from paired audio and video~\citep{senocak2018localize,chen2021hardway,mo2022easyway}.

\begin{wrapfigure}{r}{0.52\textwidth}
  \captionsetup{font=small}
  \centering
  \includegraphics[width=\linewidth]{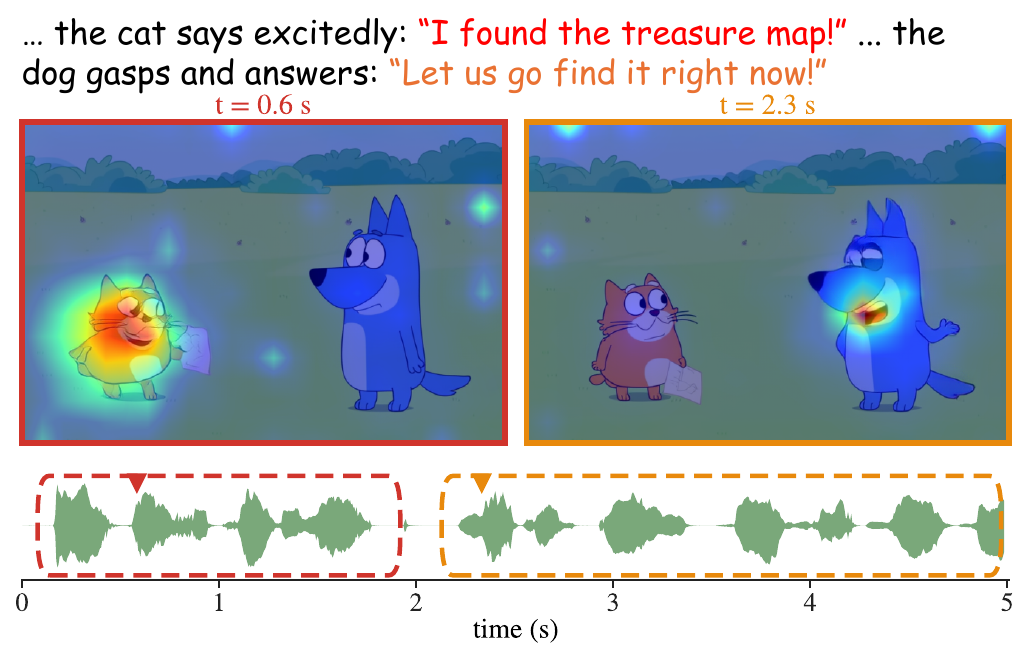}
  \caption{\textbf{V2A cross-attention localizes AV-critical tokens.}}
  \label{fig:v2a}
\end{wrapfigure}
In joint audio-video generation, the local visual quality of sound-emitting regions decisively shapes perceived quality. These AV-critical regions also dominate the audio stream's visual conditioning and thus govern audio-video alignment. Yet uniform caching treats all tokens equally, calling for localizing these regions and treating them differently.

We observe that the model already carries this signal: the V2A attention maps of AV-DiTs on the last step of the warm-up stage consistently highlight AV-critical regions such as sounding subjects and their sound-emitting regions (Fig.~\ref{fig:v2a}). This concentration remains essentially consistent at subsequent steps. The V2A cross-attention map is thus an intrinsic localizer of AV-critical tokens, which the recompute token-set below protects alongside fast-moving ones.

\noindent\textbf{AV-critical token selection.}
The first constituent identifies AV-critical tokens from the V2A cross-attention map. As in layer-adaptive attention for long video generation~\citep{tian2026freeloc}, we choose layers empirically. V2A attention is more concentrated in some middle layers, so we average the maps over a set $\mathcal{L}$ of those layers. On the last warm-up step, we denote by $Q^{a}_l$ the audio queries and by $K^{v}_l$ the video keys of layer $l\in\mathcal{L}$, with $i=1,\dots,N^v$ indexing video tokens and $N^a$ the number of audio tokens. We define each video token's AV-critical score $C_{i}$ as its V2A saliency, the attention it receives from the audio queries, averaged over queries and layers:
{\small
\begin{equation}
C_{i}=\frac{1}{\lvert\mathcal{L}\rvert\,N^a}\sum_{l\in\mathcal{L}}\sum_{q=1}^{N^a}\biggl[\mathrm{softmax}\biggl(\frac{Q^{a}_l\,(K^{v}_l)^{\top}}{\sqrt{d}}\biggr)\biggr]_{q,i}.
\label{eq:v2a}
\end{equation}}A high $C_i$ marks a video token the audio stream consistently attends to. Recomputing these AV-critical tokens preserves the sounding subjects' local visual quality. Since they also dominate the audio content through the V2A interaction, keeping them fresh reduces the semantic AV misalignment caching would otherwise induce.

Beyond AV-criticality, video tokens exhibit spatial-temporal redundancy, which the second constituent measures in the output space via velocity dynamics. We score token $i$ by the relative change of its velocity output, $A_{i}=\frac{\norm{O_{i,t}-O_{i,t-1}}_1}{\norm{O_{i,t-1}}_1}$, a direct measure of its redundancy. While small-$A_{i}$ tokens evolve slowly and are well approximated by cached velocities, high-$A_{i}$ tokens change rapidly, and caching drives them off the denoising trajectory.

The two constituents are complementary but incommensurable: $C_i$ is an attention mass, $A_i$ a relative velocity change. We therefore normalize each over video tokens, $\bar{C_{i}}=\frac{C_{i}}{\sum_{j} C_{j}}$ and $\bar{A_{i}}=\frac{A_{i}}{\sum_{j} A_{j}}$, token $i$'s fractions of the total AV-criticality and velocity dynamics. We fuse them into a single recompute priority $u_{i}=\max\bigl(\bar{C_{i}},\,\bar{A_{i}}\bigr)$, so a token is reusable only when both constituents deem it unimportant. Given a reuse ratio $\rho\in[0,1)$, we cast selection as budget-constrained maximization: reuse as many tokens as possible while capping the reused set's priority mass at a fraction $\rho$ of the total,
\begin{equation}
\max_{\mathcal{R}_t}\ \lvert\mathcal{R}_t\rvert
\qquad
\text{s.t.}\quad
\sum_{i\in\mathcal{R}_t} u_{i}\le\rho\sum_{i=1}^{N^v} u_{i}.
\label{eq:reuse-budget}
\end{equation}
This admits an exact greedy solution: sort tokens by $u_{i}$ ascending and grow $\mathcal{R}_t$ until budget exhaustion, yielding the longest feasible reuse prefix.
Tokens in $\mathcal{R}_t$ reuse their cached outputs, and the rest form the active set $\mathcal{I}_t^v$, recomputed at the token-level compute step. Because the budget caps importance mass rather than token count, selection adapts to each step's content: concentrated importance licenses aggressive reuse, while a diffuse distribution shrinks the reuse set toward denser computation.

\noindent\textbf{Implementation detail of token-level compute.}
We cache keys and values to preserve spatial context for active video tokens, much as autoregressive video models cache them to retain temporal context~\citep{tian2026headforcing}. At each video full-compute (dense) step, AVCache stores the video self-attention key-value pairs (KVs) with their original rotary position embeddings (RoPE)~\citep{su2024roformer} applied. At token-level steps, the cached KVs are concatenated to complete the full KV sequence, over which the active queries attend.
The cache applies only to video self-attention, while text and cross-modal attention run only on the active tokens (the V2A cross-attention also refreshes its cached delta $\delta_l$ at these steps).
To further reduce overhead, we concatenate active and cached KVs directly in sequence instead of restoring them to their original positional indices. Correctness is preserved: the cached keys already carry their original RoPE, and attention is permutation-invariant to KV ordering. Skipping this costly positional-restoration step makes KV-cache storage and retrieval virtually overhead-free.

However, the similarity between cached and current KVs decays over timesteps, so the cache gradually turns stale, and the Kalman filter needs true observations of the video output variation, available only at full video compute steps. AVCache therefore interleaves full compute steps with token-level ones when the cross-modal-aware criterion triggers a video computation, periodically refreshing the KV cache and feeding the filter fresh observations.

\section{Experiments}

\subsection{Experimental Settings}

\noindent\textbf{Base Models and Compared Methods.}
We evaluate AVCache on two state-of-the-art dual-stream AV-DiTs, LTX-2 \citep{hacohen2026ltx2} and Ovi \citep{low2025ovi} (and JavisDiT \citep{liu2025javisdit} in the supplementary), against representative caching-based acceleration methods: TeaCache \citep{liu2025teacache}, MagCache \citep{ma2025magcache}, TaylorSeer \citep{liu2025taylorseer}, and ToCa \citep{zou2025toca}. Since independent per-modality gating severely degrades quality, TeaCache and MagCache share one schedule gated by the video cache error, TaylorSeer keeps per-modality caches under the same skip intervals, and ToCa applies token-level caching to video tokens only.

\noindent\textbf{Evaluation Metrics.}
We evaluate on 600 prompts uniformly sampled across all categories of JavisBench \citep{liu2025javisdit}. Inference efficiency is measured by sampling latency and the speedup ratio over the vanilla model. For video, we assess reconstruction fidelity
using PSNR, SSIM~\citep{wang2004ssim}, and LPIPS \citep{zhang2018lpips}.
Audio reconstruction fidelity is measured by Mel distance, multi-resolution STFT distance (MR-STFT)~\citep{yamamoto2020parallel}, and SI-SDR~\citep{leroux2019sdr}. Following JavisBench, AV alignment is assessed along two axes: AV semantic consistency, via audio-video ImageBind similarity (AV-IB) \citep{Girdhar_2023_CVPR} and AVHScore~\citep{mao2024tavgbench}, and AV synchronization, via JavisScore \citep{liu2025javisdit} and DeSync \citep{iashin2024synchformer}.

\noindent\textbf{Implementation Details.}
For all AV-DiTs, following prior works \citep{ma2025magcache}, we keep the first $20\%$ of denoising steps as the full-compute warm-up stage and reserve the last two steps as the refinement stage. The skip threshold $\tau$ is set to $0.25$ for LTX-2 and $0.15$ for Ovi, with the token reuse ratio fixed at $\rho=0.5$ throughout. We set $Q=0.05$ and $R=0.05$ for both models. The cross-modal coupling tables are calibrated offline with only 8 different prompts. All latencies are measured on B300 GPUs.

\subsection{Main Results}
\begin{table}[htbp]
  \centering
  \footnotesize
  \renewcommand{\arraystretch}{1.05}
  \setlength{\tabcolsep}{2.2pt}
  \begin{adjustbox}{max width=\linewidth}
  \begin{tabular}{l|ccc|ccc|cccc|cc}
    \toprule
    \multirow{2}{*}{\textbf{Model}}
      & \multicolumn{3}{c|}{\textbf{Video Fidelity}}
      & \multicolumn{3}{c|}{\textbf{Audio Fidelity}}
      & \multicolumn{4}{c|}{\textbf{AV Alignment}}
      & \multicolumn{2}{c}{\textbf{Efficiency}} \\
      & PSNR\,$\uparrow$ & SSIM\,$\uparrow$ & LPIPS\,$\downarrow$
      & Mel\,$\downarrow$ & MR-STFT\,$\downarrow$ & SI-SDR\,$\uparrow$
      & AV-IB\,$\uparrow$ & AVH\,$\uparrow$ & JavisS.\,$\uparrow$ & DeSync\,$\downarrow$
      & Lat.\,(s)\,$\downarrow$ & Speedup\,$\uparrow$ \\
    \midrule
    LTX-2
      & -- & -- & -- & -- & -- & -- & 0.238 & 0.232 & 0.203 & 0.645 & 26.41 & 1.00$\times$ \\
    \ + TeaCache
      & 20.23 & 0.763 & 0.226 & 2.149 & 1.106 & $-$4.83 & 0.213 & 0.211 & 0.181 & 0.673 & 12.79 & 2.07$\times$ \\
    \ + MagCache
      & 23.25 & 0.826 & 0.178 & 2.075 & 1.202 & $-$8.41 & 0.216 & 0.217 & 0.186 & 0.670 & 11.80 & 2.24$\times$ \\
    \ + TaylorSeer
      & 21.52 & 0.795 & 0.190 & 1.740 & 0.973 & $-$2.42 & 0.211 & 0.219 & 0.183 & 0.692 & 13.78 & 1.92$\times$ \\
    \ + ToCa
      & 21.31 & 0.780 & 0.210 & 3.136 & 1.253 & $-$6.80 & 0.220 & \textbf{0.222} & 0.189 & 0.717 & 17.61 & 1.50$\times$ \\
    \rowcolor{oursrow}
    \ + \textbf{Ours (AVCache)}
      & \textbf{25.84} & \textbf{0.882} & \textbf{0.119} & \textbf{0.719} & \textbf{0.783} & $\mathbf{-0.06}$ & \textbf{0.224} & 0.221 & \textbf{0.196} & \textbf{0.654} & \textbf{11.58} & \textbf{2.28}$\times$ \\
    \midrule
    Ovi
      & -- & -- & -- & -- & -- & -- & 0.227 & 0.233 & 0.200 & 0.628 & 129.8 & 1.00$\times$ \\
    \ + TeaCache
      & 16.75 & 0.683 & 0.391 & 3.793 & 1.455 & $-$8.83 & 0.216 & 0.222 & 0.189 & 0.633 & 69.3 & 1.87$\times$ \\
    \ + MagCache
      & 26.02 & 0.864 & 0.113 & 1.285 & 0.992 & $-$2.66 & 0.221 & 0.229 & 0.197 & 0.636 & 53.9 & 2.41$\times$ \\
    \ + TaylorSeer
      & 16.84 & 0.686 & 0.381 & 3.650 & 1.486 & $-$8.37 & 0.218 & 0.225 & 0.191 & 0.629 & 67.0 & 1.94$\times$ \\
    \ + ToCa
      & 23.35 & 0.827 & 0.174 & 2.883 & 1.236 & $-$6.32 & 0.215 & 0.221 & 0.188 & 0.713 & 78.0 & 1.66$\times$ \\
    \rowcolor{oursrow}
    \ + \textbf{Ours (AVCache)}
      & \textbf{29.06} & \textbf{0.907} & \textbf{0.084} & \textbf{0.551} & \textbf{0.698} & $\mathbf{1.30}$ & \textbf{0.227} & \textbf{0.232} & \textbf{0.201} & \textbf{0.621} & \textbf{52.8} & \textbf{2.46}$\times$ \\
    \bottomrule
  \end{tabular}
  \end{adjustbox}
  \caption{Quantitative comparison on LTX-2 and Ovi. Best cached results are in \textbf{bold}.}
  \label{tab:main}
\end{table}

\noindent\textbf{Quantitative Comparison.}
Table~\ref{tab:main} shows the quantitative comparison on LTX-2 and Ovi. At comparable speedups, AVCache obtains the best score on nearly every quality metric and stays closest to the original output in both modalities. The advantage is also pronounced on the AV-alignment axis: AVCache maintains high semantic consistency and synchronization, whereas every baseline method shows a drop.

\begin{figure}[htbp]
  \centering
  \includegraphics[width=\linewidth]{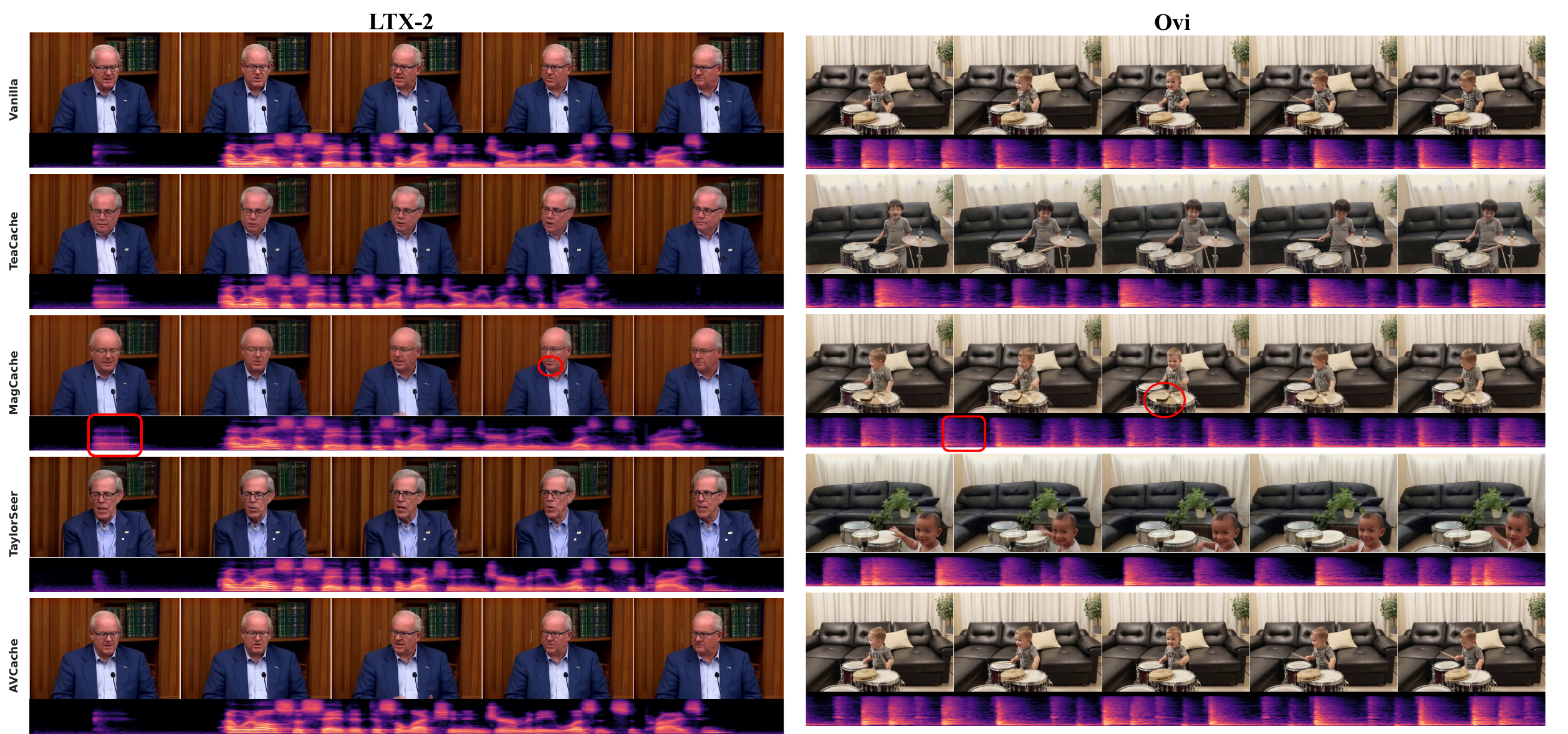}
  \caption{Qualitative comparison between AVCache and baselines on LTX-2 and Ovi.}
  \label{fig:qualitative}
\end{figure}

\noindent\textbf{Qualitative Comparison.}
Fig.~\ref{fig:qualitative} compares representative video frames and mel-spectrograms across methods. Baselines degrade in both visual and audio fidelity. More importantly, they show characteristic modality-blind caching artifacts: blurred or distorted fine structure in sound-emitting regions (mouths, instruments). These degradations compound into audible desynchronization, with speech onsets missing mouth movements and impacts trailing visible contact. AVCache instead keeps sound-emitting regions sharp, preserves the vanilla onset structure, and locks audio events to their visual sources. Its outputs are perceptually near-indistinguishable from vanilla at matched speedup.

\subsection{Ablation Studies}
We conduct ablation studies on LTX-2, and more ablations are provided in the supplementary.

\begin{table}[htbp]
  \centering
  \small
  \renewcommand{\arraystretch}{1.05}
  \setlength{\tabcolsep}{4pt}
  \begin{adjustbox}{width=\linewidth}
  \begin{tabular}{l|c|cc|cc|cc}
    \toprule
    \multirow{2}{*}{\textbf{Variant}} & \multirow{2}{*}{\textbf{Speedup}\,$\uparrow$}
      & \multicolumn{2}{c|}{\textbf{Video Fidelity}}
      & \multicolumn{2}{c|}{\textbf{Audio Fidelity}}
      & \multicolumn{2}{c}{\textbf{AV Alignment}} \\
      & & PSNR\,$\uparrow$ & LPIPS\,$\downarrow$
      & Mel\,$\downarrow$ & MR-STFT\,$\downarrow$
      & AV-IB\,$\uparrow$ & JavisS.\,$\uparrow$ \\
    \midrule
    \rowcolor{oursrow}
    \textbf{AVCache (full)} & 2.28$\times$ & 25.84 & 0.119 & 0.719 & 0.783 & 0.224 & 0.196 \\
    \midrule
    w/ synchronous audio & 2.30$\times$ & 24.06 & 0.166 & 1.091 & 0.884 & 0.219 & 0.189 \\
    w/o V2A delta & 2.28$\times$ & 25.02 & 0.128 & 1.693 & 0.967 & 0.217 & 0.186 \\
    w/ cached KV & 2.17$\times$ & 25.88 &0.119 & 0.709 & 0.773 & 0.225 & 0.196 \\
    \midrule
    w/o Kalman & 2.28$\times$ & 24.32 & 0.151 & 1.012 & 0.951 & 0.221 & 0.191\\
    w/o coupling terms & 2.28$\times$ & 25.09 & 0.137 & 0.901 & 0.889 & 0.218 & 0.190 \\
    \midrule
    w/o interleaved full refresh & 2.81$\times$ & 19.97 & 0.342 & 2.013 & 1.113  & 0.208  & 0.180 \\
    w/o token-level compute & 2.03$\times$ & 25.95 & 0.112 & 0.712 & 0.781  & 0.224 & 0.197 \\
    \bottomrule
  \end{tabular}
  \end{adjustbox}
  \caption{Ablation study on LTX-2, with variants tuned to a matched speedup except for w/ cached KV, w/ synchronous audio, interleaved full refresh, and token-level compute. The shaded row denotes the default setting.}
  \label{tab:abl}
\end{table}

\noindent\textbf{Effectiveness of Each Component.}
Table~\ref{tab:abl} isolates the three components on LTX-2, most variants tuned to a matched speedup so that quality differences reflect design choices, not compute budgets.
(1) Coupling-preserving asynchronous schedule (CAS).
Removing CAS simply makes audio follow the video skip decisions. This adds almost no speedup, since audio takes only a few percent of a step, yet degrades audio fidelity and synchronization. Keeping the asynchronous schedule but removing the V2A delta injection strips audio's per-layer visual conditioning on video-reuse steps. In this case, AV alignment and audio reconstruction quality drop sharply, confirming that the cached V2A deltas preserve cross-modal coupling. 
Moreover, caching per-layer video keys and values instead of the V2A deltas brings no clear quality gain while running slower and using more memory.
(2) Cross-modal-aware skip criterion.
Replacing the Kalman-based drift criterion with an EasyCache-style one degrades all metrics under the same budget.
Gating on unimodal video drift alone, without the two coupling terms, stretches reuse intervals across strongly coupled steps. The V2A source then turns stale when audio needs it most, degrading AV alignment and audio quality. The coupling terms convert this alignment risk into earlier recomputation.
(3) Token-level selective compute.
Removing token-level compute costs some speed yet barely improves audio or video quality, so the token granularity supplies extra acceleration at low quality cost.
Finally, running every triggered computation at the token level without interleaved full-compute steps lets the KV cache turn stale, and the accumulated error severely degrades both audio and video quality.

\begin{wraptable}{r}{0.63\textwidth}
  \captionsetup{font=small}
  \centering
  \footnotesize
  \renewcommand{\arraystretch}{1.05}
  \setlength{\tabcolsep}{1.6pt}
  \begin{adjustbox}{width=\linewidth}
  \begin{tabular}{lccccccc}
    \toprule
    \multicolumn{8}{c}{\textbf{(a) Token-selection scores}} \\
    \textbf{Setting} & Spd.$\uparrow$ & PSNR$\uparrow$ & LPIPS$\downarrow$ & Mel$\downarrow$ & MR-STFT$\downarrow$ & AV-IB$\uparrow$ & JavisS.$\uparrow$ \\
    \midrule
    \rowcolor{oursrow}
    \textbf{Full ($C_i, A_i$)} & 2.28$\times$ & 25.84 & 0.119 & 0.719 & 0.783 & 0.224 & 0.196 \\
    w/o $C_i$ & 2.28$\times$ & 25.10 & 0.131 &0.759  & 0.808 & 0.221 & 0.194 \\
    w/o $A_i$ & 2.28$\times$ & 25.67 &0.122& 0.848  & 0.844 & 0.220 & 0.191 \\
    \midrule
    \multicolumn{8}{c}{\textbf{(b) Hyperparameter sensitivity}} \\
    $\tau=0.10$ & 1.58$\times$ & 30.19 & 0.061 & 0.512 & 0.688 & 0.229 & 0.198 \\
    $\tau=0.15$ & 1.79$\times$ & 28.93 & 0.075 & 0.581 & 0.703& 0.231 & 0.200\\
    $\tau=0.20$ & 2.02$\times$ & 26.65 & 0.112 & 0.644& 0.714 & 0.224 & 0.195 \\
    \rowcolor{oursrow}
    $\boldsymbol{\tau=0.25}$ & 2.28$\times$ & 25.84 & 0.119 & 0.719 & 0.783 & 0.224 & 0.196 \\
    $\tau=0.30$ & 2.37$\times$ & 24.98 &0.142 & 0.764 & 0.812 & 0.221 & 0.194 \\
    $\tau=0.40$ & 2.59$\times$ & 23.87 & 0.183& 0.814 & 0.836 & 0.214 & 0.192 \\
    \addlinespace[0pt]
    $\rho=0.1$ & 2.08$\times$ & 25.89 & 0.117 & 0.710 & 0.777 & 0.224 & 0.198 \\
    $\rho=0.3$ & 2.19$\times$ & 25.90 & 0.118 & 0.726 & 0.790 & 0.225 & 0.196 \\
    \rowcolor{oursrow}
    $\boldsymbol{\rho=0.5}$ & 2.28$\times$ & 25.84 & 0.119 & 0.719 & 0.783 & 0.224 & 0.196 \\
    $\rho=0.7$ & 2.31$\times$ & 25.53 & 0.123 & 0.733 & 0.791 & 0.222 & 0.194 \\
    $\rho=0.9$ & 2.33$\times$ & 24.96 & 0.131 & 0.748 & 0.802 & 0.220 & 0.191 \\
    \bottomrule
  \end{tabular}
  \end{adjustbox}
  \caption{Compact ablations on LTX-2. (a) The two token-selection scores at a matched reuse budget. (b) Sensitivity to $\tau$ and $\rho$. Shaded rows are the defaults.}
  \label{tab:selection-hyper}
\end{wraptable}

\noindent\textbf{Token selection method.}
Table~\ref{tab:selection-hyper} (a) shows that the two selection scores are complementary. Dropping the velocity score $A_i$ preserves global video fidelity but hurts audio quality and alignment; dropping the AV-critical score $C_i$ better preserves audio quality and alignment but degrades visual details.

\noindent\textbf{Hyperparameter Analysis.}
We ablate two hyperparameters in Table~\ref{tab:selection-hyper} (b). The skip threshold $\tau$ traces the speed-quality frontier: raising it lengthens reuse intervals and increases speedup while quality decays smoothly, and the resulting frontier dominates the baselines'. The token reuse ratio $\rho$ is insensitive over a broad range, since the budget constraint in Eq.~\eqref{eq:reuse-budget} adapts the reused set to each step's importance distribution, while only aggressive ratios erode fidelity.

\FloatBarrier
\section{Conclusion}

We present AVCache, exploiting the streams' compute asymmetry: negligible-latency audio runs every step while caching targets video; on skip steps, cached per-layer V2A attention residuals keep audio visually conditioned. Skips are gated by online Kalman-filter video-drift estimation and Cross-Modal Coupling Invariance, our finding that cross-modal influence relative to a modality's change depends only on the timestep and is calibrated once. Compute steps recompute only AV-critical tokens, located by V2A attention, and fast-changing ones.

\FloatBarrier
\Needspace{8\baselineskip}
{\small
\setlength{\bibsep}{3pt plus 1pt minus 1pt}
\bibliographystyle{ieeenat_fullname}
\bibliography{aaai2027}}

\clearpage
\appendix
\section*{Supplementary Material}
\setcounter{figure}{0}\setcounter{table}{0}\setcounter{algorithm}{0}
\renewcommand{\thefigure}{S\arabic{figure}}
\renewcommand{\thetable}{S\arabic{table}}
\renewcommand{\thealgorithm}{S\arabic{algorithm}}
\setcounter{equation}{0}
\renewcommand{\theequation}{S\arabic{equation}}
\renewcommand{\theHequation}{supp.\arabic{equation}}
\crefalias{section}{appendix}\crefalias{subsection}{appendix}

\section{Derivation of Kalman Drift Estimation}
\label{supp:kalman}

\paragraph{Kalman recursion and optimal gain.}
Equation~\eqref{eq:kf-model} of the main paper gives the state and observation models.
Suppose the posterior at step $t-1$ is
$r_{t-1}^m\mid z_{1:t-1}^m\sim
\mathcal{N}(\hat r_{t-1|t-1}^m,P_{t-1|t-1}^m)$. The random walk gives the
prediction
\begin{equation}
\hat r_{t|t-1}^m=\hat r_{t-1|t-1}^m,
\qquad
P_{t|t-1}^m=P_{t-1|t-1}^m+Q.
\label{eq:supp-kf-predict}
\end{equation}
On a reuse step, no new observation is available. The predicted mean is kept
while its variance grows by $Q$. At a full compute step, the new ratio gives
an observation $z_t^m=r_t^m+\epsilon_t$, where
$\epsilon_t\sim\mathcal{N}(0,R)$. We combine the prediction and observation
with a gain $K_t^m$ as
\begin{equation}
\begin{aligned}
\hat r_{t|t}^m
&=(1-K_t^m)\hat r_{t|t-1}^m+K_t^m z_t^m,\\
P_{t|t}^m(K_t^m)
&=(1-K_t^m)^2P_{t|t-1}^m+(K_t^m)^2R.
\end{aligned}
\end{equation}
The second line follows because the prediction error and measurement noise
are independent. We choose $K_t^m$ to minimize this variance. Setting
$\partial P_{t|t}^m/\partial K_t^m
=-2(1-K_t^m)P_{t|t-1}^m+2K_t^mR=0$ gives
\begin{equation}
\begin{aligned}
K_t^m&=\frac{P_{t|t-1}^m}{P_{t|t-1}^m+R},\\
\hat r_{t|t}^m&=\hat r_{t|t-1}^m+K_t^m
\bigl(z_t^m-\hat r_{t|t-1}^m\bigr),\\
P_{t|t}^m&=\bigl(1-K_t^m\bigr)P_{t|t-1}^m.
\end{aligned}
\label{eq:supp-kf}
\end{equation}
The second line gives the state update in Eq.~\eqref{eq:kf-update} of the main paper, accompanied by the Kalman gain and posterior variance updates in the first and third lines. Under the
Gaussian model, the resulting $\hat r_{t|t}^m$ is the MMSE estimate of the
ratio.

In practice, we allow at most five steps without an observation. If this
limit is reached, AVCache forces a full video computation and updates the
filter with the fresh ratio. This correction keeps the drift estimate
accurate during long reuse runs.

\paragraph{Kalman filter initialization.}
The recursion in Eq.~\eqref{eq:supp-kf} needs initial values for the mean and
variance. Every warm-up step is fully computed and provides an observation
$z_t^m$. The ratio changes quickly in this stage. Fusing these early
observations would keep old values in the estimate. We instead reset the
filter after each full computation,
\begin{equation}
\hat r_{t|t}^m\leftarrow z_t^m,
\qquad
P_{t|t}^m\leftarrow P_0,
\label{eq:supp-kf-init}
\end{equation}
where $P_0=1\gg R$. This large variance reflects that the mean comes from
only one observation. We use this reset at each full compute step within the
first $20\%$ steps. The update in Eq.~\eqref{eq:supp-kf} starts
after this window. The result is not sensitive to $P_0$. At the first update,
the gain is
$K_t^m=(P_0+Q)/(P_0+Q+R)\approx 1$ for any $P_0\gg R$. The new observation
therefore removes most of the effect of the initial value.

\section{More Validation of Cross-Modal Coupling Invariance}
\label{supp:invariance}

The coupling tables are calibrated once on eight prompts under a single
configuration and then reused without recalibration. This section validates
the assumptions behind this design: the coupling profiles remain stable
across samplers, guidance scales, resolutions, and video lengths; the A2V
numerator is spatially specific to sound-producing regions; the cross-modal
and total output changes remain directionally aligned, supporting the norm
ratios in main-paper Eqs.~\eqref{eq:a2v_shares}/\eqref{eq:share-v2a}; and the V2A error ratio remains stable within the
reuse window.

\paragraph{Stability across samplers, guidance, resolution, and length.}
We vary the sampler, guidance scale, resolution, and video length one at a
time from the deployed setting. Table~\ref{tab:supp-inv-cfg} lists all tested
configurations. For each setting, we recalibrate both coupling tables on the
same eight prompts with matched seeds. This isolates the effect of the changed
factor from prompt sampling noise.
$S_t^{v2a}$ is always evaluated at the deployed window $k{=}5$.
Table~\ref{tab:supp-inv-grid} reports the geometric-mean level ratio and
Spearman shape correlation against the deployed table over the middle stage step
range. A level ratio of $1.00$ means that the overall coupling magnitude is
unchanged. The shaded row summarizes two additional same-size recalibrations
at the deployed configuration, using prompt sets that are disjoint from the
calibration set and from each other. Its $\pm$ value is the largest deviation
from $1.00$, and its reported $\rho$ is the lower correlation of the two.
Thus, the recalibrated tables
have level ratios within $1.00\pm0.04$ ($\rho\ge0.99$) for $S^{a2v}$ and
within $1.00\pm0.06$ ($\rho\ge0.99$) for $S^{v2a}$. Across the displayed configuration changes,
the largest level deviation is $0.03$, and every shape correlation stays at
or above $0.97$. Table~\ref{tab:supp-inv-grid} therefore confirms that the coupling profiles
remain stable enough for the once-calibrated table to transfer across these
settings without recalibration.

\begin{table}[htbp]
\centering
\footnotesize
\setlength{\tabcolsep}{5pt}
\begin{tabular}{@{}ll cc@{}}
\toprule
\multirow{2}{*}{Factor} & \multirow{2}{*}{Deployed} &
\multicolumn{2}{c}{Modified setting} \\
\cmidrule(l){3-4}
 & & $\downarrow$ & $\uparrow$ \\
\midrule
Sampler & Euler & \multicolumn{2}{c}{grad.-estimating Euler ($\gamma{=}2.0$)} \\
Guidance (v\,/\,a) & 3.0\,/\,7.0 & 2.0\,/\,5.0 & 4.5\,/\,9.0 \\
Resolution & $512{\times}768$ & $384{\times}576$ & $768{\times}1152$ \\
Length & 121\,frames & 61\,frames & 241\,frames \\
\bottomrule
\end{tabular}
\caption{Configurations probed in Table~\ref{tab:supp-inv-grid}. Each row
varies a single factor away from the deployed configuration (second column),
giving one lower ($\downarrow$) and one upper ($\uparrow$) setting, except for
the sampler.
Everything else is held at the deployed value: $40$ sampling steps,
a $2{:}3$ aspect ratio, matched seeds, and, in the guidance rows, every
guidance parameter other than the CFG scale.}
\label{tab:supp-inv-cfg}
\end{table}

\begin{table}[htbp]
\centering
\footnotesize
\setlength{\tabcolsep}{5pt}
\begin{tabular}{@{}l cc cc@{}}
\toprule
 & \multicolumn{2}{c}{$S_t^{a2v}$} & \multicolumn{2}{c}{$S_t^{v2a}$ ($k{=}5$)} \\
\cmidrule(lr){2-3} \cmidrule(l){4-5}
Configuration change & ratio & $\rho$ & ratio & $\rho$ \\
\midrule
\rowcolor{oursrow}
none (recalib.\ spread) & $1.00{\pm}0.04$ & 0.99 & $1.00{\pm}0.06$ & 0.99 \\
sampler: alt.\ solver & 0.99 & 0.99 & 0.98 & 0.99 \\
guidance $\downarrow/\uparrow$ & 1.00/0.99 & 0.99/0.99 & 1.01/0.99 & 0.99/0.99 \\
resolution $\downarrow/\uparrow$ & 1.01/0.99 & 0.98/0.99 & 1.02/0.99 & 0.98/0.99 \\
length $\downarrow/\uparrow$ & 1.02/0.98 & 0.98/0.97 & 1.03/0.97 & 0.99/0.98 \\
\bottomrule
\end{tabular}
\caption{Configuration stability of the coupling tables on LTX-2:
geometric-mean level ratio (recalibrated\,/\,deployed) and Spearman shape
correlation $\rho$ over the gated step range, with eight prompts represented
per configuration. In the shaded reference row, the $\pm$ value reports the
largest level-ratio deviation across two disjoint same-size recalibrations,
and $\rho$ is their lower shape correlation.}
\label{tab:supp-inv-grid}
\end{table}

\begin{figure}[htbp]
\centering
\includegraphics[width=\linewidth]{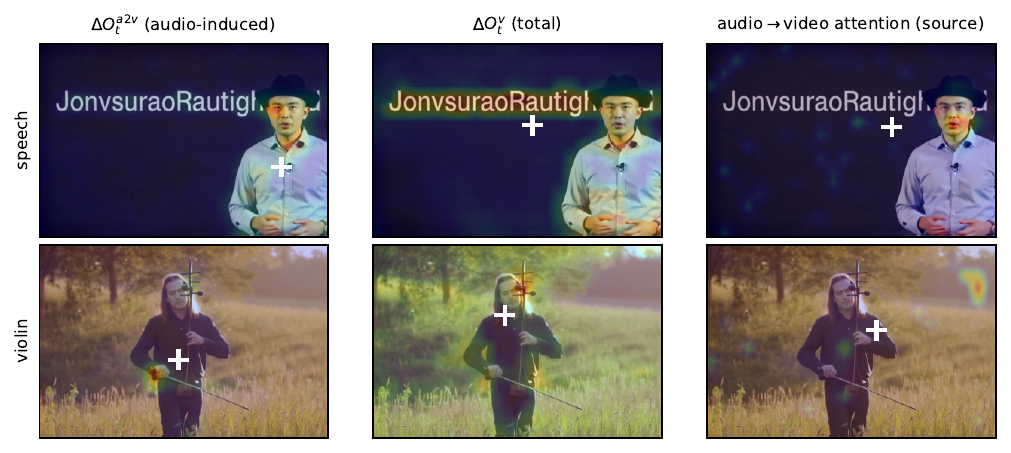}
\caption{Spatial specificity of the coupling numerator. The audio-induced change $\Delta O_t^{a2v}$ concentrates on the
sound-emitting region, matching the
V2A attention map (right), whereas the total change
$\Delta O_t^v$ spreads over much larger, mostly source-unrelated regions.}
\label{fig:supp-a2v-spatial}
\end{figure}

\paragraph{Spatial specificity of the coupling numerator.}
To better understand cross-modal coupling, we observe that $\Delta O_t^{a2v}$ is also a
\emph{spatially} faithful readout of cross-modal influence. Resolving both
quantities of main-paper Eq.~\eqref{eq:a2v_shares} per video token shows that they occupy different
regions: $\Delta O_t^{a2v}$ is consistently the more concentrated map
and it aligns
more closely with where the audio attends in the cross-modal attention (the
V2A attention map, which serves as our sound-source reference),
whereas $\Delta O_t^v$ exhibits no such alignment.
In scenes with a localized source, the effect is directly visible
(Fig.~\ref{fig:supp-a2v-spatial}): the audio-induced change concentrates on
the speaker's face or on the instrument being played, whereas the total
change is dominated by whatever else the denoiser is refining, such as
background structure covering much larger areas. The
numerator of $S_t^{a2v}$ therefore isolates the cross-modally driven subset
of the output change rather than restating the overall content change,
which is precisely what makes it a meaningful measure of cross-modal
influence.

\begin{figure}[htbp]
\centering
\includegraphics[width=0.65\linewidth]{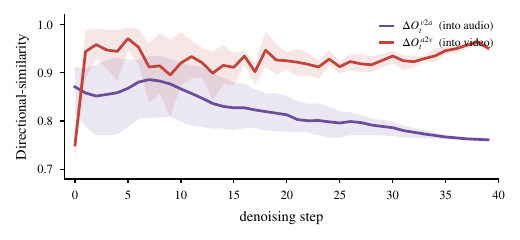}
\caption{Qualitative visualization of directional-similarity curves
between the cross-modal output change and the total output change of the
receiving modality. The curves show that the two output changes are largely
aligned in direction.}
\label{fig:supp-coupling-direction}
\end{figure}

\paragraph{Geometric justification of the coupling ratio.}
Figure~\ref{fig:supp-coupling-direction} provides a qualitative view of the
directional agreement between each cross-modal output change and the total
change of the receiving modality. Both curves remain high: A2V stays
close to one over most denoising steps, while V2A is relatively stable early
and decreases mildly later. This directional
agreement gives a geometric justification for the norm ratios in
main-paper Eqs.~\eqref{eq:a2v_shares}--\eqref{eq:share-v2a}. Let $\mathbf{x}_t$ and $\mathbf{y}_t$ denote the cross-modal and
total output-difference vectors before taking norms, respectively. For
$c_t=\cos(\mathbf{x}_t,\mathbf{y}_t)>0$, write
$\mathbf{x}_t=\alpha_t\mathbf{y}_t+\mathbf{r}_t$, where
$\alpha_t=\langle\mathbf{x}_t,\mathbf{y}_t\rangle/\|\mathbf{y}_t\|_2^2$ and
$\mathbf{r}_t\perp\mathbf{y}_t$. Then
\begin{equation}
\left|\frac{\|\mathbf{x}_t\|_1}{\|\mathbf{y}_t\|_1}-\alpha_t\right|
\leq \frac{\|\mathbf{r}_t\|_1}{\|\mathbf{y}_t\|_1}
\leq \frac{\sqrt{d}\,\|\mathbf{x}_t\|_2}{\|\mathbf{y}_t\|_1}
\sqrt{1-c_t^2},
\end{equation}
where $d$ is the output dimension. Thus, when the directional residual is
small, the $L_1$-norm ratio directly estimates the trajectory-aligned
cross-modal contribution $\alpha_t$, with the displayed bound quantifying
the approximation error.

\paragraph{Error-ratio stability within the reuse window.}
Main-paper Eq.~\eqref{eq:share-v2a} defines $S_t^{v2a}$ as the mean of the per-age
ratio $\Delta O_{t+j}^{v2a}/\Delta O_{t+j}^a$ over the reuse window, on the
grounds that this ratio remains fairly stable within the window under
moderate reuse. We measure this ratio directly on LTX-2: the video latent
is frozen at a compute step, the audio branch is re-evaluated with stale
versus fresh conditioning at each of the following $k=5$ steps, and
both quantities in the same equation are formed at every (anchor step, age) cell over
$40$ generations; the per-age profile below is the median over generations
and anchor steps. The median per-age ratios are
$0.33/0.30/0.28/0.26/0.25$ for $j{=}1,\dots,5$, showing only modest variation
within the reuse window. This stable profile supports the window mean in
the same equation. Anchor steps are pooled only for this diagnostic: the equation averages
over reuse age at a fixed $t$, while the per-step table $S_t^{v2a}$ preserves
variation across $t$.

\section{V2A Approximation: Fresh, Stale KV, and Frozen Delta}
\label{supp:v2a}

At a video reuse step, fresh V2A uses the current audio query and the current
video keys and values. It serves as the oracle path. Stale KV keeps the video
keys and values from the latest video compute step. It recomputes V2A with the
current audio query. Frozen delta directly adds the cached residual
$\delta_l$. This is the path used by AVCache. The no V2A variant removes this
residual.

The frozen delta path is the deployed V2A mechanism reflected in Eq.~\eqref{eq:share-v2a} of the main paper, while stale KV provides an alternative that recomputes V2A cross-attention with the current audio query. Table~\ref{tab:supp-v2a-paths}
compares the three paths that can be used while video is reused. The values
follow the LTX-2 protocol in the main paper.

\begin{table}[htbp]
  \centering
  \footnotesize
  \renewcommand{\arraystretch}{0.95}
  \setlength{\tabcolsep}{5pt}
    \begin{tabular}{l|cc|cccc}
    \toprule
    \multirow{2}{*}{\textbf{V2A path}}
      & \multicolumn{2}{c|}{\textbf{Cost}}
      & \multicolumn{4}{c}{\textbf{Quality}} \\
      & Speedup$\uparrow$ & Mem\,(GB)$\downarrow$
      & Mel$\downarrow$ & MR-STFT$\downarrow$
      & AV-IB$\uparrow$ & JavisS.$\uparrow$ \\
    \midrule
    No V2A       & 2.28$\times$ & 48.8 & 1.693 & 0.967 & 0.217 & 0.186 \\
    Stale KV     & 2.17$\times$ & 53.7 & \textbf{0.709} & \textbf{0.773}
      & \textbf{0.225} & \textbf{0.196} \\
    \rowcolor{oursrow}
    Frozen $\delta$ & 2.28$\times$ & 48.9 & 0.719 & 0.783 & 0.224
      & \textbf{0.196} \\
    \bottomrule
  \end{tabular}
  \caption{V2A approximation on LTX-2 at the default operating point.
  Speedup is end-to-end over the vanilla model and Mem is peak GPU memory,
  both measured under an identical video compute schedule so that the V2A
  mechanism is the only variable. The shaded row is the deployed AVCache
  path. Stale KV matches it in quality but costs more latency and
  $4.8$\,GB more memory; No V2A frees under $0.1$\,GB and no time.}
  \label{tab:supp-v2a-paths}
\end{table}

Stale KV and frozen $\delta$ give nearly identical quality, but not
identical cost. Stale KV has to keep the per-layer video keys and values
resident across reuse steps, which adds $4.8$\,GB of peak memory, about
fifty times the footprint of the delta cache, and it re-runs the audio
query projection, the cross-attention, and the output projection on every
reuse step, which lowers the end-to-end speedup from $2.28\times$ to
$2.17\times$. This gap widens at higher resolution or longer duration,
since the K/V footprint grows linearly with the number of video tokens
while the delta cache does not. Frozen $\delta$ costs one element-wise
addition per layer and under $0.1$\,GB, which is why removing V2A
altogether recovers no speed and no memory worth reporting.

Removing V2A causes a clear drop in audio fidelity and AV alignment. This
shows that the visual correction is important. Recomputing V2A cross-attention
via stale KV adds little quality for a measurable latency and memory cost,
confirming that the frozen delta path used in AVCache and main-paper
Eq.~\eqref{eq:share-v2a} is the better operating point.

\section{Sensitivity to the V2A Risk Weight \texorpdfstring{$\lambda_{v2a}$}{(lambda-v2a)}}
\label{supp:gating}

\paragraph{V2A risk weight $\lambda_{v2a}$.}
$\lambda_{v2a}$ is a scalar weight in the skip criterion in main-paper Eq.~\eqref{eq:gate}. It
scales $\mathcal{E}_{acc}^{v2a}$ before this term is added to the video-side
budget and compared with $\tau$. It does not affect the forward pass. Audio
is computed at every step, so both outputs needed for
$\mathcal{E}_{acc}^{v2a}$ are already available. Since $S^{v2a}$ is a table
lookup, the term adds only one relative-$L_1$ computation per step. Setting
$\lambda_{v2a}{=}0$ gives a bit-exact gate based only on the video-side terms.

The weight has two roles. First, it maps audio-side staleness to the common
video-anchored budget. The budget terms are dimensionless, but each is
normalized by its own modality's output magnitude. Equal relative errors may
therefore indicate different cache risks. Second, the weighted term is the
only way audio-side degradation can trigger a video recomputation. At
$\lambda_{v2a}{=}0$, the gate ignores stale visual conditioning used by
audio. A large weight makes
the audio term dominate and limits reuse when audio changes rapidly. An
intermediate weight instead directs more recomputations to high-coupling
steps, where $\mathcal{E}_{acc}^{v2a}$ grows fastest. The total compute budget
remains controlled by $\tau$.

The audio and video streams have different scales of relative variation.
Directly combining their error terms would ignore this difference. We correct
it with a fixed calibration factor
\begin{equation}
\lambda_{v2a}=\frac{\mu_v}{\mu_a},
\end{equation}
where $\mu_v$ and $\mu_a$ denote the mean per-step relative $L_1$ changes of
the video and audio outputs, respectively. We measure both on the same
uncached calibration trajectories used to build the cross-modal coupling
tables. This calibration gives $\lambda_{v2a}{=}1.5$, which we use in all
experiments. The sensitivity study below further shows that quality remains
stable for values near this default.

\paragraph{Quantitative sensitivity of $\lambda_{v2a}$ at matched speed.}
We further sweep
$\lambda_{v2a}\in\{0,0.5,1.0,1.5,2.0,3.0\}$ on LTX-2 and compare the
resulting video fidelity, audio fidelity, and AV alignment in
Table~\ref{tab:supp-lambda-v2a}. To separate the effect of the risk weight
from that of the compute budget, we retune only $\tau$ for each value of
$\lambda_{v2a}$ so that every setting matches the default speedup. All other inference settings and the evaluation prompts are held
fixed.

The $\lambda_{v2a}{=}0$ row, whose gate is blind to audio-side staleness error,
shows the largest degradation in audio fidelity and AV alignment, while its
video degradation is more moderate. Restoring the V2A risk progressively
improves all metrics, with a broad stable region over
$\lambda_{v2a}\in[1.0,2.0]$ and the best overall result at the default
$\lambda_{v2a}{=}1.5$. An overly large weight ($\lambda_{v2a}{=}3.0$)
slightly degrades both modalities because, under the fixed compute budget,
it over-allocates recomputations to audio-side risk while ignoring
video-side error. Thus, the matched-speed
grid supports the default as a robust balance rather than a sharply tuned
operating point.

\begin{table}[htbp]
  \centering
  \footnotesize
  \renewcommand{\arraystretch}{0.95}
  \setlength{\tabcolsep}{5pt}
    \begin{tabular}{c|c|cc|c|cc}
    \toprule
    \multirow{2}{*}{$\boldsymbol{\lambda_{v2a}}$}
      & \multirow{2}{*}{\textbf{Speedup}$\uparrow$}
      & \multicolumn{2}{c|}{\textbf{Video Fidelity}}
      & \multicolumn{1}{c|}{\textbf{Audio Fidelity}}
      & \multicolumn{2}{c}{\textbf{AV Alignment}} \\
      & & PSNR$\uparrow$ & LPIPS$\downarrow$
      & Mel$\downarrow$
      & AV-IB$\uparrow$ & JavisS.$\uparrow$ \\
    \midrule
    0.0 & 2.28$\times$ & 25.26 & 0.130 & 0.875 & 0.220 & 0.191 \\
    0.5 & 2.28$\times$ & 25.55 & 0.126 & 0.794 & 0.221 & 0.193 \\
    1.0 & 2.28$\times$ & 25.72 & 0.122 & 0.742 & 0.223 & 0.194 \\
    \rowcolor{oursrow}
    {1.5} & {2.28}$\times$ & \textbf{25.84} & \textbf{0.119}
      & \textbf{0.719} & \textbf{0.224} & \textbf{0.196} \\
    2.0 & 2.28$\times$ & 25.64 & 0.125 & 0.735 & \textbf{0.224} & \textbf{0.196} \\
    3.0 & 2.28$\times$ & 24.82 & 0.165 & 0.841 & 0.219 & 0.191 \\
    \bottomrule
  \end{tabular}
  \caption{Sensitivity to the V2A risk weight on LTX-2. For each value of
  $\lambda_{v2a}$, $\tau$ is retuned to match the default $2.28\times$
  speedup. The shaded row denotes the default setting.}
  \label{tab:supp-lambda-v2a}
\end{table}

\section{Efficiency and Memory Ledger}
\label{supp:efficiency}

\paragraph{Latency of everything that is not denoising compute.}
All end-to-end speedups in the main paper are wall-clock and therefore already
include every cost below, and this paragraph itemizes them.
On LTX-2 a full-compute forward takes ${\approx}330$\,ms (under the default setting).
Table~\ref{tab:supp-overhead} gives the ledger. The cross-modal attention that
AVCache caches is itself cheap: V2A attention costs $14.9$\,ms and A2V
$15.1$\,ms per forward, and the entire audio stream
takes $9.7$\,ms, which is why CAS buys audio
robustness at almost no latency (Table~\ref{tab:abl} of the main paper). The scheduler
itself is nearly free: the Kalman update and gate are a constant number of
scalar host operations per step ($\ll$1\,ms),
and reassembling cached K/V on token steps totals $0.19\%$ of the denoising
loop. The only non-trivial machinery runs on token-level steps: importance
scoring (${\approx}18$\,ms, recomputed whenever the active set is reseeded)
and the gather/scatter needed to route only active rows through the stack
(${\approx}29$\,ms per token forward). Both are charged only on token steps
and are outweighed by the ${\approx}116$\,ms of avoided FLOPs at the deployed
$\rho$, for a measured net gain of $12\%$ per generation from the
token level on top of step skipping.

\begin{table}[htbp]
  \centering
  \footnotesize
  \setlength{\tabcolsep}{4pt}
  \begin{tabular}{llr}
    \toprule
    \textbf{Component} & \textbf{Charged on} & \textbf{Cost} \\
    \midrule
    V2A cross-attention        & compute forwards & $14.9$\,ms \\
    A2V cross-attention        & compute forwards & $15.1$\,ms \\
    Audio stream (full)        & every step       & $9.7$\,ms \\
    Kalman update $+$ gate     & every step       & $\ll 1$\,ms \\
    Cached-K/V reassembly      & token steps      & $0.19\%$ of denoise \\
    Token importance scoring   & token steps      & ${\approx}18$\,ms \\
    Active-row gather/scatter  & token steps      & ${\approx}29$\,ms \\
    \midrule
    Avoided compute at $\rho{=}0.5$ & token steps & $-{\approx}116$\,ms \\
    \bottomrule
  \end{tabular}
  \caption{Component-latency ledger on LTX-2 (wall-clock per full-compute forward
  ${\approx}330$\,ms, which includes shared non-block overhead beyond the
  transformer-block split in Fig.~\ref{fig:latency}). End-to-end speedups in the
  main paper include all rows.}
  \label{tab:supp-overhead}
\end{table}

\paragraph{Memory.}
AVCache trades memory for speed explicitly. On LTX-2 the resident cache adds
about $8$\,GB over the vanilla model, dominated by the video self-attention
K/V cache; the V2A delta
and block-output caches account for the remainder. Storing V2A K/V cache instead of
the V2A delta would add a further $4.8$\,GB without measurable quality benefit
as shown in the main paper, which is why the delta representation is the default.

The peak memory footprints of the vanilla model, TeaCache, MagCache,
TaylorSeer, ToCa, and AVCache are $40.8/41.1/41.0/41.2/51.4/48.9$\,GB,
respectively. Disabling token-level computation in AVCache reduces its peak
memory to $41.6$\,GB, but sacrifices approximately $11\%$ of its sampling
speedup, making token-level computation an optional trade-off between memory and speed.

\section{Token Selection: Localization and Stability}
\label{supp:token}

\begin{figure}[htbp]
  \centering
  \includegraphics[width=\linewidth]{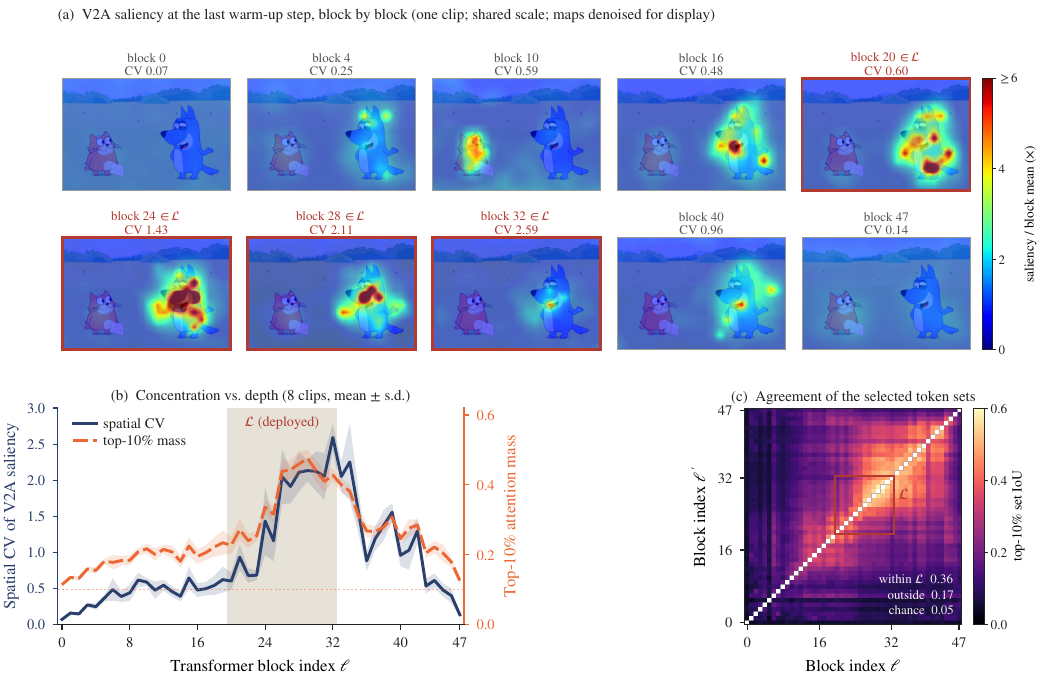}
  \caption{\textbf{V2A saliency is sharply depth-dependent, and the middle
  blocks are where it localizes.} (a) The map of main-paper Eq.~\eqref{eq:v2a} at the last warm-up
  step, block by block, on the two-speaker clip of Fig.~\ref{fig:v2a} of the main paper at the frame in which
  the second speaker replies. We can see that blocks $0$--$16$ show diffuse
  saliency, whereas the blocks inside $\mathcal{L}$
  (red frames) place a tight core on the replying speaker's mouth, and by block $47$ the map has flattened again. Panel titles give each block's spatial CV (spatial coefficient of variation), averaged over the eight probed clips. (b) Per-block spatial CV and top-$10\%$ attention-mass
  share over those clips, with the deployed
  $\mathcal{L}$ (blocks $20$--$32$) shaded, and a uniform map would give CV $0$ and
  mass $0.1$. (c) Jaccard overlap of the
  top-$10\%$ token sets between every pair of blocks (self-overlap masked): the
  middle blocks form one coherent cluster, so averaging inside $\mathcal{L}$
  reinforces one consistent set rather than blurring several.}
  \label{fig:supp-layer-depth}
\end{figure}

\paragraph{Choosing middle layers for AV-critical tokens.}
Main-paper Eq.~\eqref{eq:v2a} reads the map from a set of middle layers $\mathcal{L}$ (for LTX-2, and analogously for other AV-DiTs) because V2A saliency is sharply depth-dependent, as
Fig.~\ref{fig:supp-layer-depth} shows block by block. Capturing
all blocks at the last warm-up step on eight probed clips, the spatial
coefficient of variation of per-token saliency averages $1.57$ inside
$\mathcal{L}$ against $0.71$ elsewhere, peaking around mid blocks and collapsing to near-uniform at the first and last blocks.
Panel~(a) shows what that profile looks
like on one clip: through blocks $0$--$16$ the map is a diffuse wash, inside $\mathcal{L}$
a tight core sits on the replying speaker's mouth, and by
the last block the map has flattened again. Middle blocks are where audio
queries commit to specific video tokens, so averaging over them yields the most
discriminative map.

\begin{figure}[htbp]
  \centering
  \includegraphics[width=\linewidth]{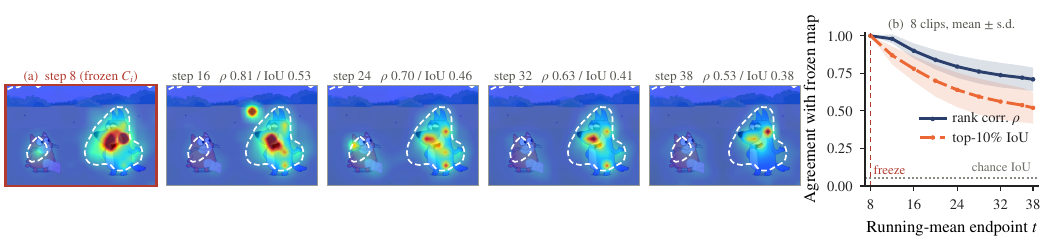}
  \caption{\textbf{The frozen selection remains focused despite gradual map
  drift.} (a) On the turn-taking clip from
  Fig.~\ref{fig:supp-layer-depth}, later re-probed maps keep their strongest
  responses on the replying speaker's mouth and largely within the frozen
  top-token set (white contours). (b) Across eight clips, agreement between the
  frozen map and the running mean of subsequent maps decreases gradually in
  both rank correlation and top-set IoU.}
  \label{fig:supp-frozen-stability}
\end{figure}

\paragraph{Temporal stability.}
$C_i$ is computed once, at the last warm-up step, and reused throughout the
middle stage. We compare it with maps re-probed at later compute steps.
We report the token rank correlation and the top-$10\%$ set IoU. The eight clips cover static single sources, speaker
turn-taking, late source entry, and camera motion. The example in Fig.~\ref{fig:v2a} of the main paper also
contains speaker turn-taking, which directly tests a case where the selected
regions can change. Across the eight clips, the frozen map remains stable
relative to the running mean of later re-probed maps. Its rank correlation is
$0.90$ at step $16$, $0.80$ at step $24$, and $0.74$ at step $32$ of $40$.
The top sets also maintain stable overlap, and high-response areas remain in
similar regions. Fig.~\ref{fig:supp-frozen-stability} shows the change in both
measures and the map on the turn-taking clip. As the dialogue progresses, the
high-response region moves within the frozen top set rather than leaving it.

\section{Generalization to Another AV-DiT Backbone}
\label{supp:third-model}

On JavisDiT~\citep{liu2025javisdit}, we validate that Cross-Modal Coupling
Invariance continues to hold and further apply AVCache to this backbone.

\begin{figure}[htbp]
  \centering
  \includegraphics[width=0.5\linewidth]{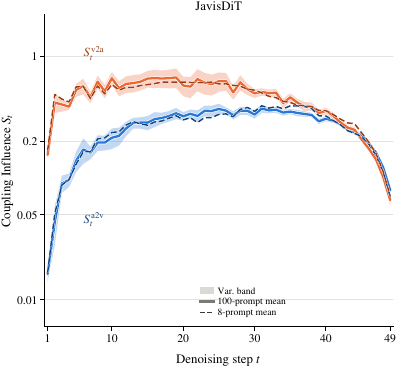}
  \caption{Coupling influence $S_t^{a2v}$ and $S_t^{v2a}$ along the JavisDiT
  trajectory (log scale). The solid
  curve is labeled as the $100$-prompt mean, and the dashed curve visualizes
  the $8$-prompt mean.}
  \label{fig:supp-third-inv-curves}
\end{figure}

\begin{figure}[htbp]
  \centering
  \includegraphics[width=\linewidth]{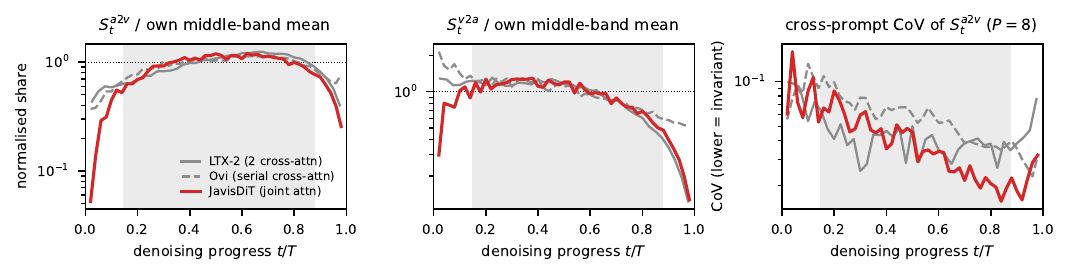}
  \caption{The normalized coupling profiles remain consistent across different
  backbones and cross-modal mechanisms.}
  \label{fig:supp-third}
\end{figure}

\paragraph{Cross-Modal Coupling Invariance for JavisDiT.}
Fig.~\ref{fig:supp-third-inv-curves} presents the JavisDiT coupling profiles
in the format of Fig.~\ref{fig:coupling} in the main paper. The profile calibrated with eight
prompts closely follows the $100$-prompt reference, showing that the coupling
pattern can be estimated reliably from a small calibration set.
Fig.~\ref{fig:supp-third} further shows that the normalized coupling profiles
remain consistent across LTX-2, Ovi, and JavisDiT despite their different
cross-modal mechanisms, confirming that this invariance transfers across
backbones.

\begin{table}[!htbp]
  \centering
  \footnotesize
  \setlength{\tabcolsep}{2pt}
  \resizebox{\linewidth}{!}{\begin{tabular}{l|ccc|ccc|ccc}
    \toprule
    \multirow{2}{*}{\textbf{Model}}
      & \multicolumn{3}{c|}{\textbf{Video Fidelity}}
      & \multicolumn{3}{c|}{\textbf{Audio Fidelity}}
      & \multicolumn{3}{c}{\textbf{AV Alignment}} \\
      & PSNR\,$\uparrow$ & SSIM\,$\uparrow$ & LPIPS\,$\downarrow$
      & Mel\,$\downarrow$ & MR-STFT\,$\downarrow$ & SI-SDR\,$\uparrow$
      & AV-IB\,$\uparrow$ & AVH\,$\uparrow$ & JavisS.\,$\uparrow$ \\
    \midrule
    JavisDiT \,\emph{\small(matched at $2.35\times$, fp32)}
      & -- & -- & -- & -- & -- & -- & 0.237 & 0.221 & 0.195 \\
    \ + TeaCache
      & 21.76 & 0.803 & 0.149 & 0.346 & 0.546 & 4.63
      & 0.223 & 0.210 & 0.183 \\
    \ + MagCache
      & 23.30 & 0.848 & 0.108 & 0.372 & 0.668 & 2.44
      & 0.228 & 0.214 & 0.190 \\
    \ + TaylorSeer
      & 22.30 & 0.828 & 0.123 & 0.255 & 0.549 & 1.61
      & 0.221 & 0.206 & 0.184 \\
    \ + ToCa
      & \multicolumn{9}{c}{\emph{not portable (factored video attention)}} \\
    \rowcolor{oursrow}
    \ + \textbf{Ours (AVCache)}
      & \textbf{26.04} & \textbf{0.888} & \textbf{0.084} & \textbf{0.186} & \textbf{0.478} & \textbf{6.15}
      & \textbf{0.231} & \textbf{0.221}& \textbf{0.197} \\
    \bottomrule
  \end{tabular}}
  \caption{Matched-latency quantitative comparison on JavisDiT~\citep{liu2025javisdit} with the video fidelity, audio fidelity, and AV alignment metrics (excluding DeSync) from the
  main paper's Table~\ref{tab:main}. Bold marks the
  best cached method per column. ToCa is omitted
  because its token-level operation is not portable to factored video attention.
  The table is matched at $2.35\times$ for each method.}
  \label{tab:supp-third-quant}
\end{table}

\paragraph{Matched-latency quantitative comparison.}
Table~\ref{tab:supp-third-quant} runs the main paper's protocol on the same
$600$-prompt set using the video fidelity, audio fidelity, and AV alignment metrics of the main
paper's Table~\ref{tab:main} (excluding DeSync), every baseline placed on its own knob ladder and interpolated
to a common $2.35\times$ speedup. At the target speed, AVCache leads the strongest
baseline in video quality, audio quality, and AV alignment. ToCa is not portable because
the factored video attention does not admit the required token subset.

\section{Additional Experiments}
\label{supp:additional}

\subsection{More Implementation Details}
\label{supp:additional:impl}
All settings not listed here follow the main paper
(warm-up $20\%$, two refinement steps, $\tau$, $\rho{=}0.5$, $Q{=}R{=}0.05$).
Within the gated middle stage, triggered computation alternates between dense
and token-level steps, and a hard cap of $5$ consecutive reuse steps forces a
dense refresh regardless of the predicted drift.
The cache holds, per transformer layer, the video keys/values, the
last dense block outputs of both streams, and the V2A cross-attention deltas. The coupling tables are calibrated once per backbone from 8 prompts
disjoint from all evaluation prompts (a few GPU-minutes, amortized over every
subsequent run) and are indexed by denoising timestep only. Latencies are
measured on a single B300 GPU.

\subsection{Ablation on the Warm-up Length}
\label{supp:additional:warmup}
The warm-up stage serves three purposes at once: it accumulates the unbiased
initialization of the drift state $(\hat r^m, P^m)$ before any gating
decision is taken, it supplies the V2A attention snapshot from which
AV-critical tokens are localized (Sec.~\ref{sec:selective-token-compute} of the main paper), and it spans
the most non-stationary part of the trajectory, where global structure is
still forming and reuse is riskiest. We sweep the warm-up length
$N_{\text{warm}}\in\{4,8,12\}$ of the $40$ denoising steps
($10\%/20\%/30\%$) on LTX-2 with all other settings fixed
(Table~\ref{tab:supp-warmup}). A shorter warm-up hands the gate a
barely-initialized filter and a premature attention snapshot inside the
high-turbulence region. A longer one improves both, but mechanically
forfeits skipping opportunities and thus caps the attainable speedup. The
deployed $20\%$ follows the convention of MagCache \citep{ma2025magcache}
and balances the two modes.

\begin{table}[H]
  \centering
  \footnotesize
  \setlength{\tabcolsep}{5pt}
  \begin{tabular}{cc|cccccc}
    \toprule
    $N_{\text{warm}}$ & Ratio & Spd.$\uparrow$ & PSNR$\uparrow$
      & LPIPS$\downarrow$ & Mel$\downarrow$ & AV-IB$\uparrow$
      & JavisS.$\uparrow$ \\
    \midrule
    4  & 10\% & 2.35$\times$ & 23.65 & 0.181 & 1.311 & 0.218 & 0.190 \\
    \rowcolor{oursrow}
    8  & 20\% & 2.28$\times$ & 25.84 & 0.119 & 0.719 & 0.224 & 0.196 \\
    12 & 30\% & 1.99$\times$ &  26.98 & 0.101 & 0.655 & 0.225 & 0.198 \\
    \bottomrule
  \end{tabular}
  \caption{Ablation of the warm-up length on LTX-2.}
  \label{tab:supp-warmup}
\end{table}

\subsection{Ablation on the Noise Parameters \texorpdfstring{$Q$ and $R$}{Q and R}}
\label{supp:additional:qr}
To assess the sensitivity of the Kalman drift estimator to its noise
parameters, we perturb $Q$ and $R$ one at a time around the deployed
$Q{=}R{=}0.05$, while keeping the threshold fixed at its deployed value
$\tau{=}0.25$ (Table~\ref{tab:supp-qr}). Overall, the results vary only
moderately across the tested settings: the speedup remains within
$2.12\times$--$2.32\times$, accompanied by relatively small changes in the
quality metrics. Lowering $Q$ to $0.005$  places more weight
on the carried state and produces a slightly smoother estimate; this yields
somewhat better quality at a modest reduction in speedup. Conversely,
lowering $R$ to $0.005$  places more weight on the latest
observation, resulting in a small speedup gain with a mild quality decrease.
These limited variations suggest that AVCache is not particularly sensitive
to $Q$ and $R$ within the evaluated range, while their ratio provides a
gentle control over the speed--quality trade-off.

\begin{table}[H]
  \centering
  \footnotesize
  \setlength{\tabcolsep}{5pt}
  \begin{tabular}{cc|cccccc}
    \toprule
    $Q$ & $R$ & Spd.$\uparrow$ & PSNR$\uparrow$ & LPIPS$\downarrow$
      & Mel$\downarrow$ & AV-IB$\uparrow$ & JavisS.$\uparrow$ \\
    \midrule
    \rowcolor{oursrow}
    0.05  & 0.05  & 2.28$\times$ & 25.84 & 0.119 & 0.719 & 0.224 & 0.196 \\
    0.005 & 0.05  & 2.12$\times$ & 26.33 &  0.111  & 0.695 & 0.225 & 0.196\\
    0.05  & 0.005 & 2.32$\times$ & 25.31 &  0.128  & 0.831& 0.221& 0.193\\
    \bottomrule
  \end{tabular}
  \caption{Ablation of the Kalman noise parameters on LTX-2 at the deployed
  threshold $\tau{=}0.25$.}
  \label{tab:supp-qr}
\end{table}

\subsection{Ablation of the Skip Criterion Terms}
\label{supp:additional:criterion}
We test four forms of main-paper Eq.~\eqref{eq:gate} on LTX-2 (Table~\ref{tab:supp-criterion}). We tune $\tau$ for each
form to keep the speedup at $2.28\times$. All other settings stay fixed.
Video drift alone gives the weakest result. The A2V and V2A terms each improve the quality metrics. Combining them together further improves audio fidelity and AV alignment.

\begin{table}[H]
  \centering
  \footnotesize
  \setlength{\tabcolsep}{5pt}
    \begin{tabular}{l|ccccc}
    \toprule
    \textbf{Criterion} & PSNR$\uparrow$ & LPIPS$\downarrow$ & Mel$\downarrow$
      & AV-IB$\uparrow$ & JavisS.$\uparrow$ \\
    \midrule
    Video drift only    & 25.09 & 0.137 & 0.901 & 0.218 & 0.190 \\
    Video drift $+$ A2V & 25.26 & 0.130 & 0.875 & 0.220 & 0.191 \\
    Video drift $+$ V2A & 25.51 & 0.125 & 0.806 & 0.221 & 0.194  \\
    \rowcolor{oursrow}
    Full main-paper Eq.~\eqref{eq:gate} & \textbf{25.84} & \textbf{0.119} & \textbf{0.719} & \textbf{0.224} & \textbf{0.196} \\
    \bottomrule
  \end{tabular}
  \caption{Ablation of the skip criterion terms on LTX-2. All variants run
  at $2.28\times$ speedup.}
  \label{tab:supp-criterion}
\end{table}

\subsection{Cross-Modal-Aware Adaptive Skipping}
\label{supp:additional:adaptivity}
\begin{figure}[H]
  \centering
  \includegraphics[width=\linewidth]{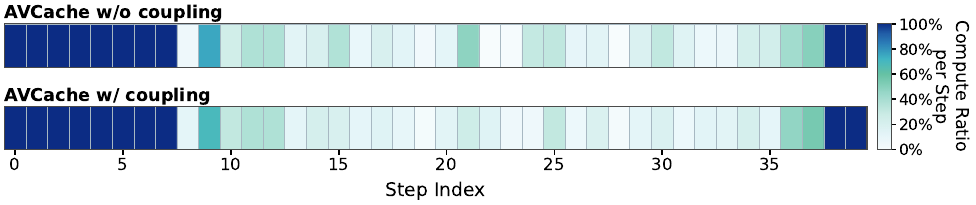}
  \caption{Mean per-step video compute ratio for AVCache with and without
  cross-modal coupling terms. Darker cells indicate that a larger fraction of
  video computation is executed at that denoising step.}
  \label{fig:supp-skip-frequency}
\end{figure}

Figure~\ref{fig:supp-skip-frequency} compares the per-step video compute ratio
of AVCache with and without the cross-modal coupling terms. The video drift
term identifies steps that matter to video quality. The coupling terms add
the cross-modal importance of each step. Their combined score makes the
adaptive gate favor steps with high video drift or strong cross-modal
influence. Under a similar compute budget, AVCache spends more computation
on these important steps and skips safer ones.

\section{Additional Qualitative Results}
\label{supp:qualitative}

\begin{figure}[p]
  \centering
  \includegraphics[width=\linewidth]{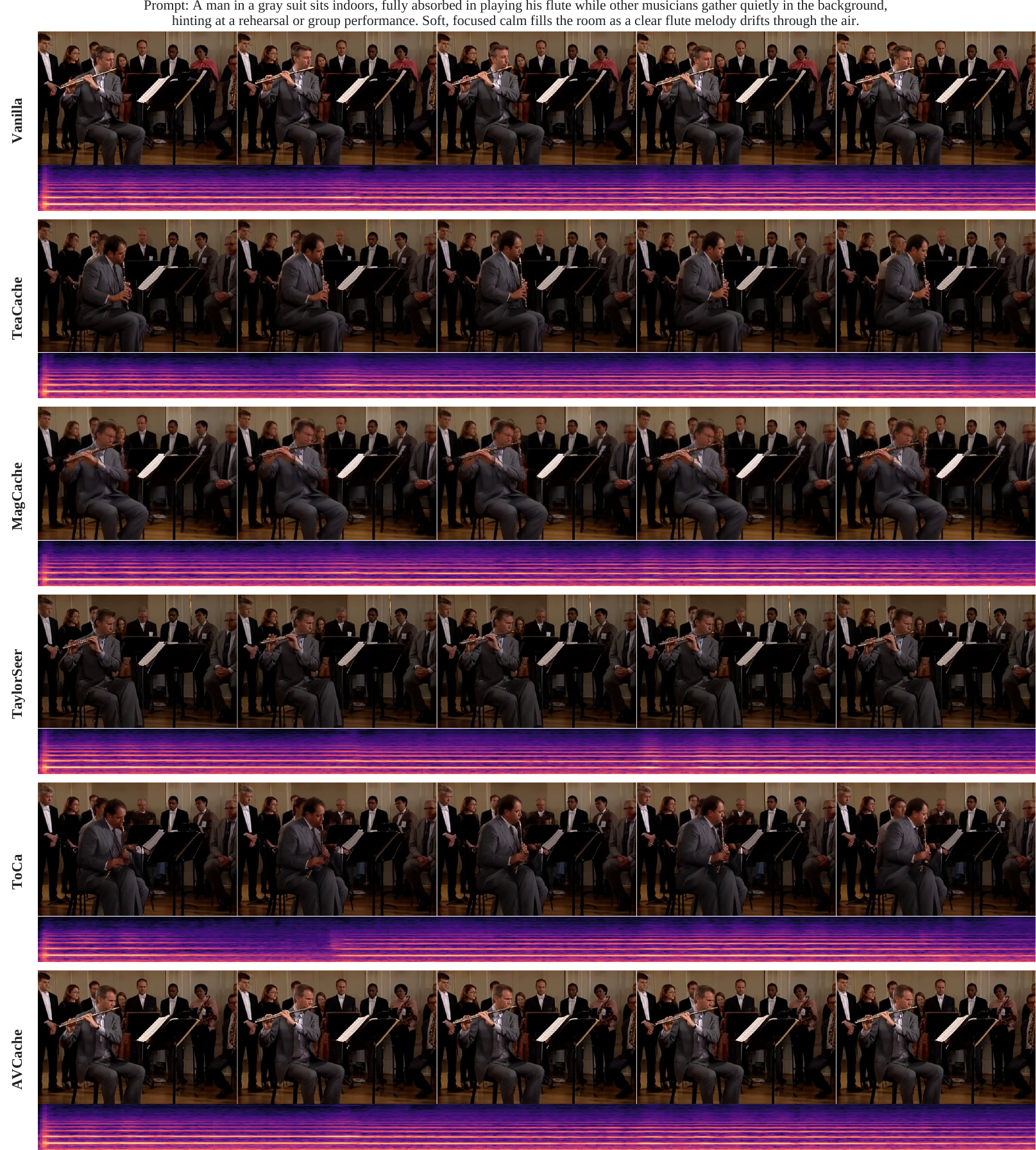}
  \caption{\textbf{LTX-2, solo flute in a rehearsal hall.} }
  \label{fig:supp-qual-ltx2-flute}
\end{figure}

\begin{figure}[p]
  \centering
  \includegraphics[width=\linewidth]{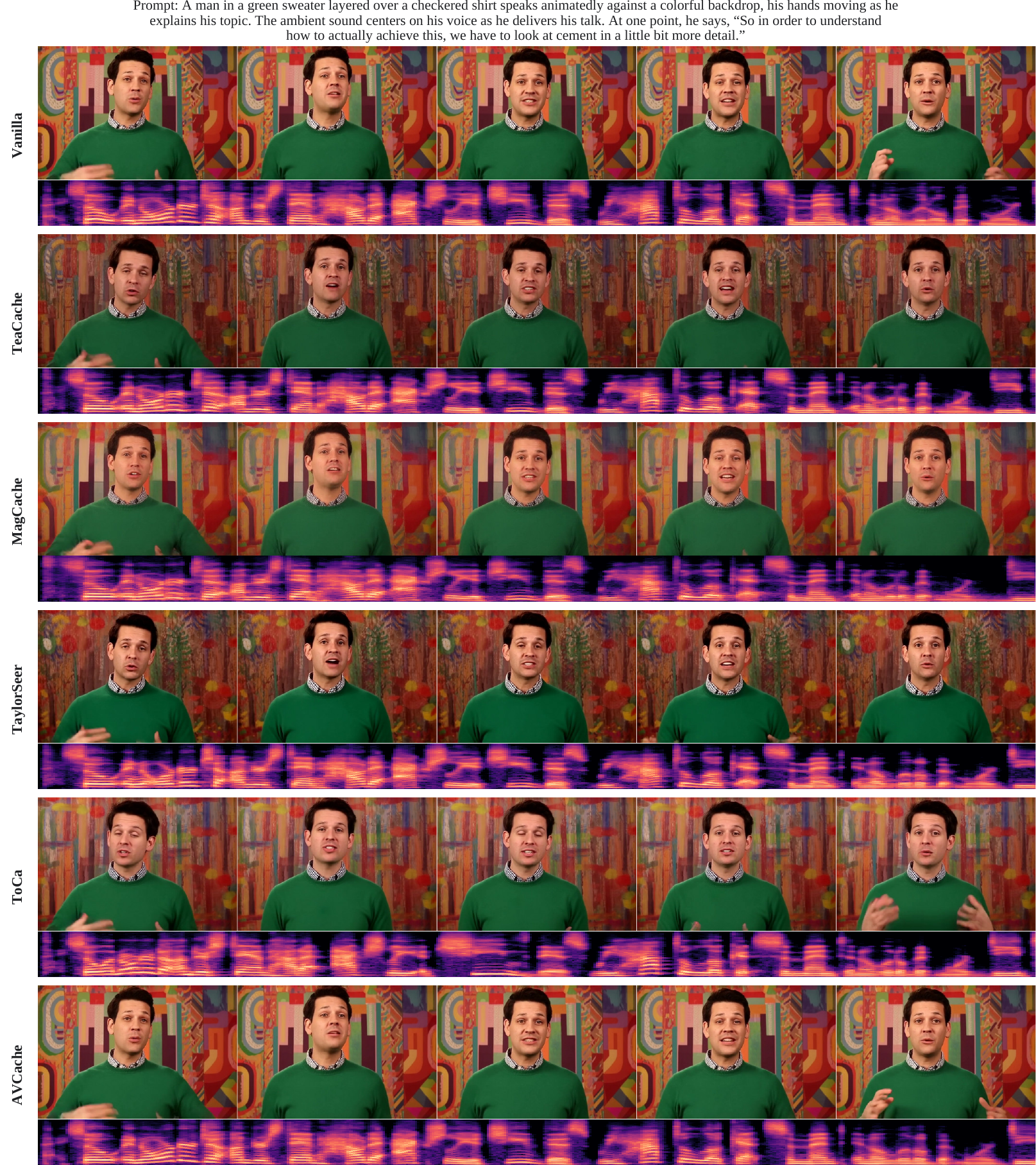}
  \caption{\textbf{LTX-2, speech against a color-block backdrop.} }
  \label{fig:supp-qual-ltx2-lecture}
\end{figure}

\begin{figure}[p]
  \centering
  \includegraphics[width=\linewidth]{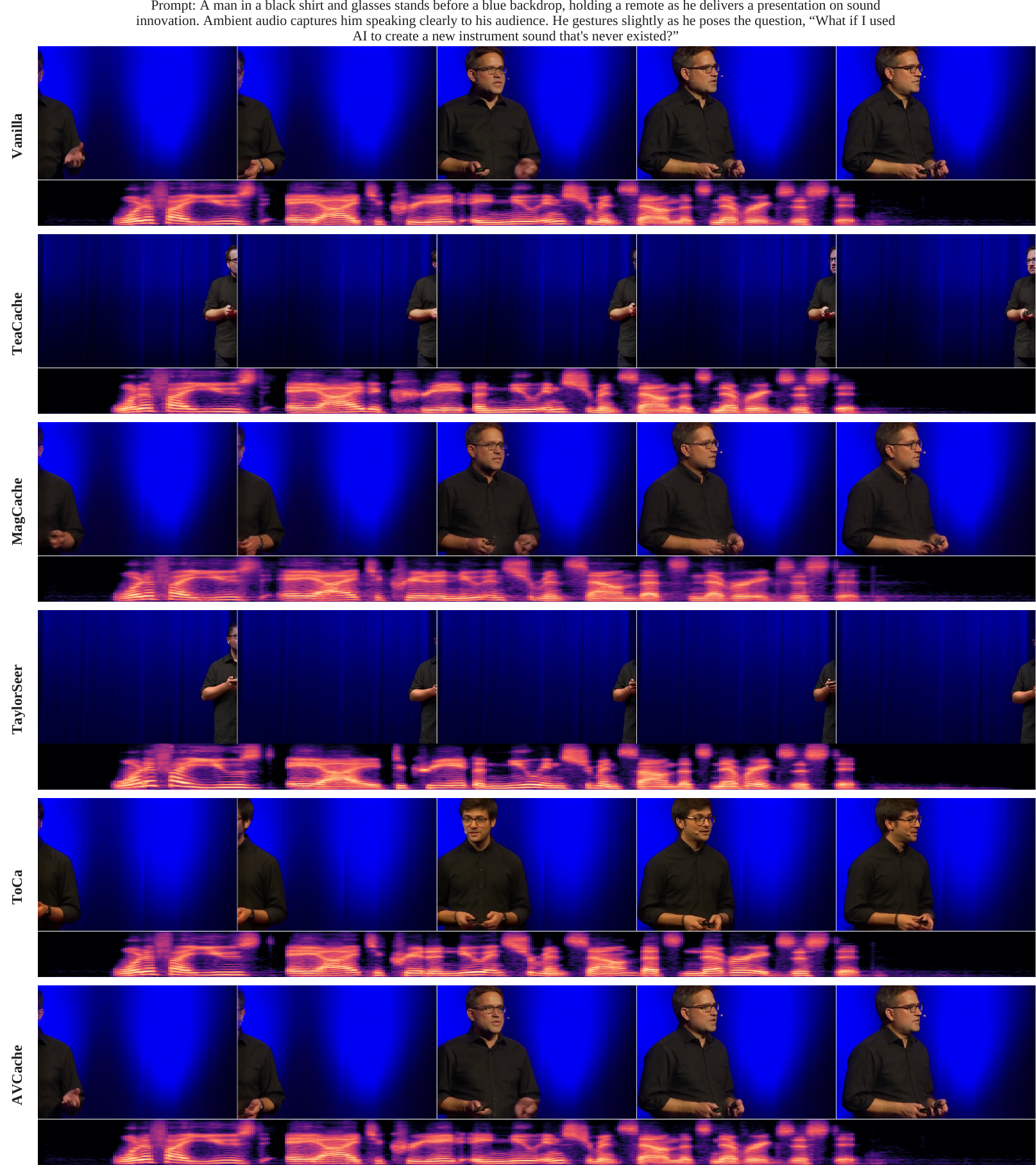}
  \caption{\textbf{LTX-2, stage presentation with a camera move.} }
  \label{fig:supp-qual-ltx2-stage}
\end{figure}

\begin{figure}[p]
  \centering
  \includegraphics[width=\linewidth]{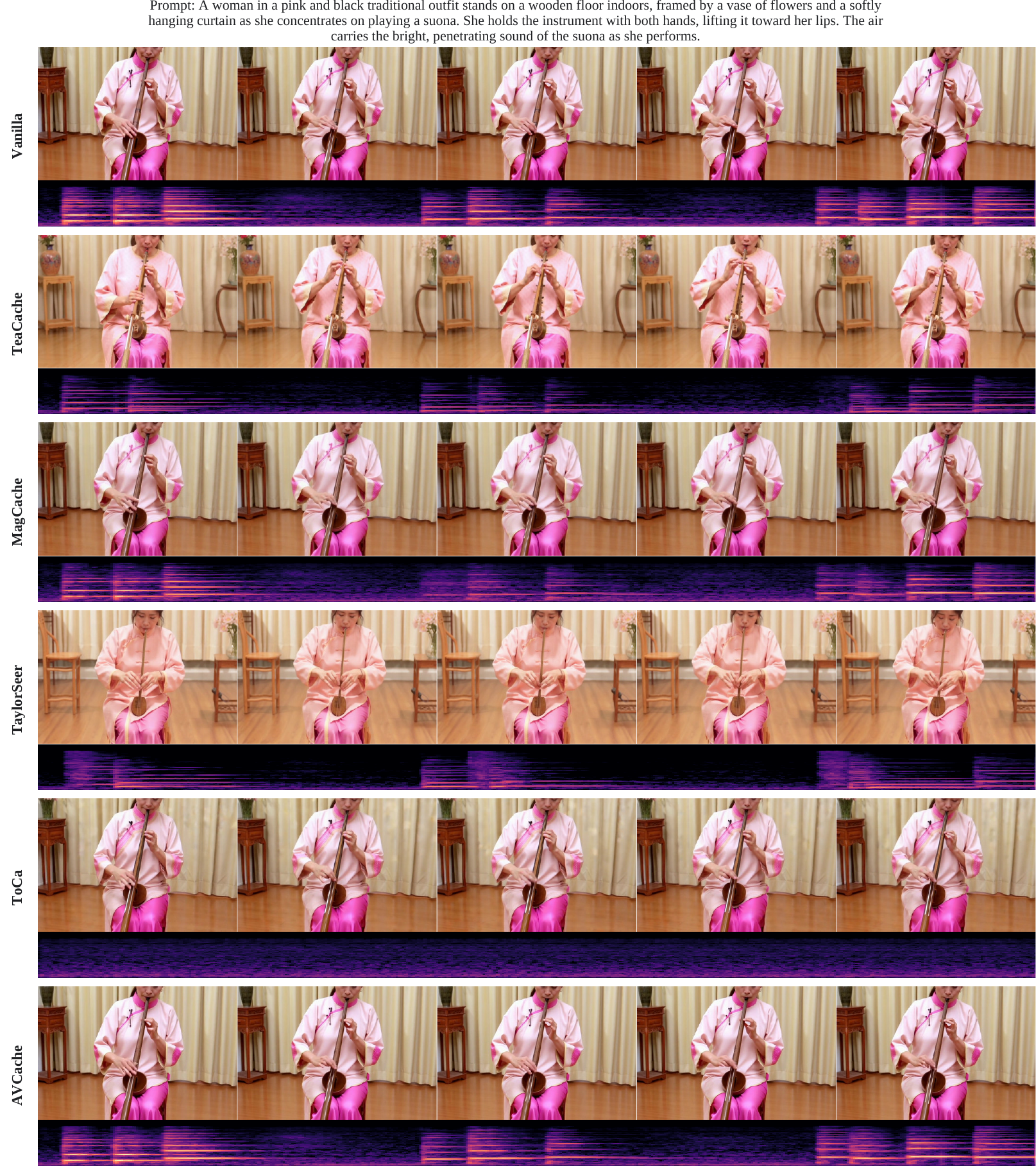}
  \caption{\textbf{Ovi, suona performance indoors.} }
  \label{fig:supp-qual-ovi-suona}
\end{figure}

\begin{figure}[p]
  \centering
  \includegraphics[width=\linewidth]{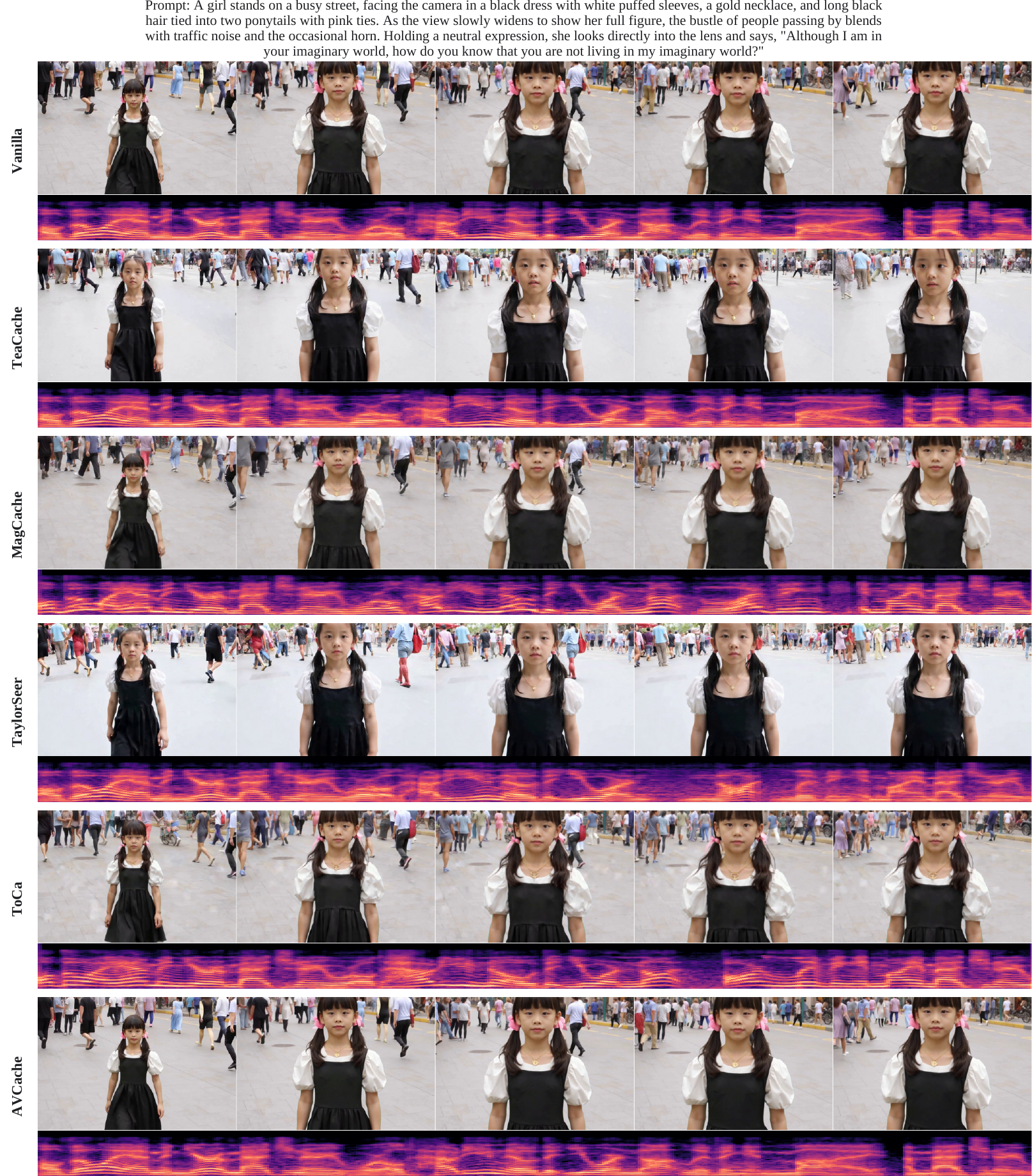}
  \caption{\textbf{Ovi, speech on a crowded street.}}
  \label{fig:supp-qual-ovi-street}
\end{figure}

\begin{figure}[p]
  \centering
  \includegraphics[width=\linewidth]{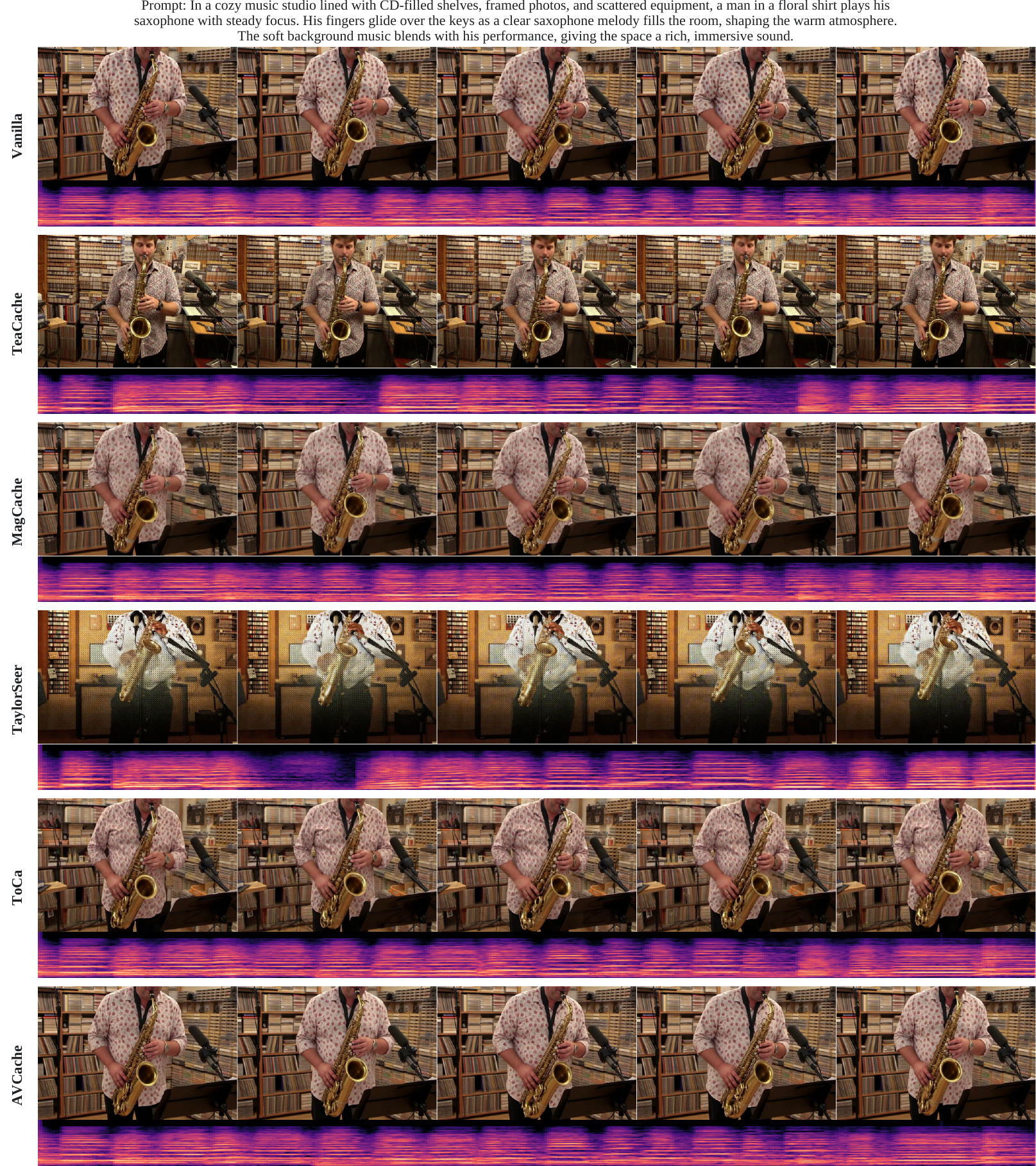}
  \caption{\textbf{Ovi, saxophone in a home studio.} }
  \label{fig:supp-qual-ovi-sax}
\end{figure}

This section extends Fig.~\ref{fig:qualitative} of the main paper with six
further side-by-side comparisons, three on LTX-2
(Figs.~\ref{fig:supp-qual-ltx2-flute}--\ref{fig:supp-qual-ltx2-stage}) and three
on Ovi (Figs.~\ref{fig:supp-qual-ovi-suona}--\ref{fig:supp-qual-ovi-sax}).

\end{document}